\pdfoutput=1
\documentclass[10pt,american,english]{IEEEtran}
\usepackage[T1]{fontenc}
\usepackage[utf8]{inputenc}
\usepackage{geometry}
\usepackage{color}
\usepackage{amsmath}
\usepackage{amsthm}
\usepackage{stackrel}
\usepackage{graphicx}

\makeatletter

\providecommand{\tabularnewline}{\\}

\theoremstyle{plain}
\newtheorem{thm}{\protect\theoremname}
\theoremstyle{definition}
\newtheorem{example}[thm]{\protect\examplename}
\theoremstyle{plain}
\newtheorem{prop}[thm]{\protect\propositionname}
\theoremstyle{definition}
\newtheorem{defn}[thm]{\protect\definitionname}
\theoremstyle{plain}
\newtheorem{lem}[thm]{\protect\lemmaname}
\theoremstyle{remark}
\newtheorem{rem}[thm]{\protect\remarkname}

\usepackage{babel}
\usepackage{algorithm}
\usepackage{algpseudocode}

\providecommand{\lemmaname}{Lemma}
\providecommand{\remarkname}{Remark}
\providecommand{\theoremname}{Theorem}

\providecommand{\definitionname}{Definition}

\addto\captionsamerican{\renewcommand{\definitionname}{Definition}}
\addto\captionsamerican{\renewcommand{\examplename}{Example}}
\addto\captionsamerican{\renewcommand{\lemmaname}{Lemma}}
\addto\captionsamerican{\renewcommand{\propositionname}{Proposition}}
\addto\captionsamerican{\renewcommand{\remarkname}{Remark}}
\addto\captionsamerican{\renewcommand{\theoremname}{Theorem}}
\addto\captionsenglish{\renewcommand{\definitionname}{Definition}}
\addto\captionsenglish{\renewcommand{\examplename}{Example}}
\addto\captionsenglish{\renewcommand{\lemmaname}{Lemma}}
\addto\captionsenglish{\renewcommand{\propositionname}{Proposition}}
\addto\captionsenglish{\renewcommand{\remarkname}{Remark}}
\addto\captionsenglish{\renewcommand{\theoremname}{Theorem}}

\providecommand{\examplename}{Example}

\providecommand{\propositionname}{Proposition}

\makeatother

\usepackage{babel}
\addto\captionsamerican{\renewcommand{\definitionname}{Definition}}
\addto\captionsamerican{\renewcommand{\examplename}{Example}}
\addto\captionsamerican{\renewcommand{\lemmaname}{Lemma}}
\addto\captionsamerican{\renewcommand{\propositionname}{Proposition}}
\addto\captionsamerican{\renewcommand{\remarkname}{Remark}}
\addto\captionsamerican{\renewcommand{\theoremname}{Theorem}}
\addto\captionsenglish{\renewcommand{\definitionname}{Definition}}
\addto\captionsenglish{\renewcommand{\examplename}{Example}}
\addto\captionsenglish{\renewcommand{\lemmaname}{Lemma}}
\addto\captionsenglish{\renewcommand{\propositionname}{Proposition}}
\addto\captionsenglish{\renewcommand{\remarkname}{Remark}}
\addto\captionsenglish{\renewcommand{\theoremname}{Theorem}}
\providecommand{\definitionname}{Definition}
\providecommand{\examplename}{Example}
\providecommand{\lemmaname}{Lemma}
\providecommand{\propositionname}{Proposition}
\providecommand{\remarkname}{Remark}
\providecommand{\theoremname}{Theorem}

\begin{document}
\title{Error Rate Analysis of Coded Transmission over Deletion Channels with
Applications to DNA Storage}
\author{Javad Haghighat and Tolga M. Duman,~\IEEEmembership{Fellow,~IEEE}\thanks{J. Haghighat is with the Department of Electrical and Electronics
Engineering, TED University, 06420 Ankara, Turkey. T. M. Duman is
with the Department of Electrical and Electronics Engineering, Bilkent
University, 06800 Ankara, Turkey (e-mail: javad.haghighat@tedu.edu.tr,
duman@ee.bilkent.edu.tr)}\thanks{This work was funded by the European Union through the ERC Advanced
Grant 101054904: TRANCIDS. Views and opinions expressed are, however,
those of the authors only and do not necessarily reflect those of
the European Union or the European Research Council Executive Agency.
Neither the European Union nor the granting authority can be held
responsible for them. \protect \protect \protect \\
 Part of the material in this paper was presented in IEEE ISIT 2026
\cite{Haghighat2026}.}}
\maketitle
\begin{abstract}
We derive bounds and approximations on the frame error rate of coded
transmission schemes over channels with a fixed number of deletions.
We demonstrate how to numerically evaluate these bounds for a concatenated
scheme comprising an outer finite-state code, e.g., convolutional
code, and an inner marker code in the context of 4-ary transmission.
To this end, we develop a trellis diagram that jointly tracks the
behavior of two independent encoders and their corresponding independent
channels. We also show how to extend this approach to channels with
a random number of deletions. Numerical results validate the accuracy
of the analysis and illustrate how code design choices affect error
probability over deletion channels. While the focus is on 4-ary transmission
motivated by applications such as DNA storage, the approach can be
adapted to other input and output alphabets, other synchronization
error channels, as well as to different error-correcting codes that
are defined through trellis diagrams. 
\end{abstract}


\section{Introduction}\label{sec:Introduction}

Deletion channels model scenarios in which transmitted symbols are
either received intact or deleted, where deletion means that the symbol
is dropped by the channel. These channels are a subclass of the broader
class of insertion, deletion, and substitution (IDS) channels, also
known as channels with synchronization errors.

Research on IDS channels spans several directions, including fundamental
capacity analysis, achievable rate characterization and practical
code constructions \cite{Mitzenmacher2009}, \cite{Cheraghchi2021}.
Numerous works focus on constructing practical schemes capable of
handling synchronization errors, including watermark-based, marker-based,
and convolutional-based coding schemes \cite{Davey2001}, \cite{Ratzer2005},
\cite{Mercier2009}, \cite{Mansour2010}, \cite{Maarouf2023}. More
advanced coding techniques for IDS channels, including LDPC and polar
coding techniques are studied in \cite{Wang2011}, \cite{Shibata2019},
\cite{Tal2022}, \cite{Sun2022}. Error correction over non-binary
insertion and deletion channels is also considered in previous works
including \cite{Yi2024}, \cite{Nguyen2024}. Furthermore, information-theoretic
bounds and achievable rates for IDS channels are studied in several
works including \cite{Drinea2007}, \cite{Fertonani2010}, \cite{Rahmati2015},
\cite{Pernice2024}, \cite{Rahmati2014}. A more detailed review of
the related literature is given in Section \ref{sec:Review-of-Previous}.

More recently, synchronization-error coding has found importance in
DNA storage systems, where insertions and deletions can occur during
the synthesis (writing), storage, and sequencing (reading) stages
\cite{Milenkovic2024}, \cite{Shomorony2021}. For example, some bases
in a DNA strand may fail to be read by the sequencer due to limitations
in DNA sequencing technology, leading to deletion errors \cite{Milenkovic2024},
\cite{Shomorony2021}, \cite{McBain2025}. Hence, to ensure reliable
recovery of the information after the sequencing process, it is essential
to employ channel codes specifically designed to mitigate deletion
errors during the encoding stage prior to synthesis. It is worth noting
that insertion and substitution errors may also occur during the synthesis,
storage, and sequencing processes; however, in this paper, we focus
exclusively on deletion errors.

Since the DNA alphabet consists of four symbols (A, G, C, and T),
we study the error probability of 4-ary coded transmission over a
deletion channel. We derive an upper bound for the frame error rate
(FER) by introducing a bipartite graph whose left nodes represent
the codewords and whose right nodes represent the noisy received vectors.
First, we bound the FER in terms of the edge--degree distribution
of this graph. Next, we define a set of joint codeword--deletion
patterns (JCD set) and bound its cardinality in terms of the bipartite
graph's edge--degree distribution. Using these results, we obtain
a general FER bound expressed as a function of the JCD set cardinality
for arbitrary coding schemes.

We then show how to compute the JCD set cardinality for finite-state
codes, enabling evaluation of an upper bound on the error probability
for such codes.{} To this end, we define a process in which two independently
generated codewords are transmitted simultaneously over two independent
channels. These simultaneous transmissions are virtual and are introduced
solely for the sake of the analysis. We refer to this process as the
simultaneous transmission of two codewords over two deletion channels,
abbreviated as the STCD process. We also introduce a trellis diagram,
referred to as the joint encoder--channel (JEC) trellis diagram,
and establish a one-to-one correspondence between the set of all STCD
processes and the set of all paths in the JEC trellis diagram. This
correspondence is then used to determine the JCD set cardinality and,
consequently, to evaluate the error probability upper bound.

Furthermore, we derive an approximation for the FER and verify its
accuracy through simulations. This approximation can be used to quickly
estimate the code performance and gain insight into the system behavior
without conducting lengthy simulations. The developed methodology
provides a practical tool for identifying good finite-state codes,
i.e., those with lower FERs. It also enables a systematic search for
finite-state codes that offer superior performance to convolutional
codes with the same number of states and same decoding complexity.
Using this code design approach, we show that one can find finite-state
codes that substantially outperform convolutional codes in terms of
achieved FER with the same decoding complexity. The study emphasizes
4-ary transmission due to its relevance in DNA-storage contexts; however,
the framework is flexible and can be adapted to arbitrary alphabets,
a range of synchronization-error channels, and other trellis-defined
coding schemes.

The remainder of this paper is organized as follows. We review previous
work in Section \ref{sec:Review-of-Previous} and present our system
model in Section \ref{sec:System-Model}. In Section \ref{sec:Performance-general},
we derive an upper bound and an approximation of the FER for arbitrary
coding schemes over deletion channels. Section \ref{sec:Analysis-for-Concatenated}
provides a detailed error-rate analysis for the case of finite-state
codes, and Section \ref{sec:Code-Design} discusses code design. Numerical
results are presented in Section \ref{sec:Numerical-Results}, and
conclusions are drawn in Section \ref{sec:Conclusions}.

\section{Review of Previous Work}\label{sec:Review-of-Previous}

Research on coding for synchronization-error channels has intensified
in recent years, largely due to the demands of DNA data storage and
other emerging communication technologies. Classical trellis-based and convolutional code decoding techniques have been extended to operate under synchronization impairments. For example, it was shown in \cite{Mercier2009} that the Viterbi algorithm can be modified to correct deletion errors while still identifying the closest codeword. A more general trellis description capable of handling insertions, deletions, and substitutions was later developed in \cite{Mansour2010}, enabling both Viterbi and Log-MAP decoders without altering the encoder structure.

Beyond conventional trellis decoding, several works propose introducing
additional structure, such as markers or watermarks, to combat synchronization
errors. Marker codes combining LDPC codes with inserted markers were
introduced in \cite{Ratzer2005}, and it was shown that they outperform
watermark codes at low insertion-deletion probabilities and benefit
significantly from iterative decoding. A complementary approach appears
in \cite{Davey2001}, which exploits expanded non-binary symbol sets
to embed watermark information directly into the transmitted symbols.
Soft information extracted through a forward--backward algorithm
is then fed to an outer decoder, enabling reliable recovery even under
severe insertion and deletion events.

Motivated by DNA storage, recent research has also focused on scenarios
where multiple noisy reads of the same DNA strand are available. The
concatenated coding framework of \cite{Maarouf2023} develops exact
and approximate multi-read decoders by jointly modeling the inner
code and channel through a hidden Markov model. These methods yield
notable performance improvements over single-read decoding and enable
optimization of both inner synchronization codes and outer LDPC or
polar codes.

Parallel progress has been made toward understanding channel capacity
and achievable rates over synchronization error channels. In \cite{Fertonani2010},
genie-aided techniques are used to derive tighter upper and lower
bounds on the capacity of the binary deletion channel. In \cite{Rahmati2015},
a fragmentation-based channel representation yields capacity inequalities
that further improve upper bounds for high-deletion binary and nonbinary
deletion channels, with extensions to more general synchronization-error
models. A near-tight upper bound on the mutual information of the
deletion channel for uniform inputs was established in \cite{Pernice2024}.
In the context of nanopore-sequenced DNA storage, authors in \cite{McBain2025}
provide achievable rate estimates for the NNC-Scrappie model using
dynamic time-warping-based analysis and show that practical rates
between $0.64$ and $1.18$ bits per base are feasible depending on
nanopore quality.

On the code-construction front, several works develop non-binary and
DNA-oriented synchronization-error-correcting codes. Differential
Varshamov--Tenengolts (VT) codes studied in \cite{Nguyen2024} provide
simpler and more efficient encoders than classical VT codes while
maintaining single insertion/deletion correction capability, and their
extension to differential shifted VT codes yields improved burst-deletion
performance. More general non-binary deletion-correcting codes with
near-optimal redundancy were constructed in \cite{Sima2020a}, achieving
polynomial complexity for large alphabets. Systematic versions of
these codes were introduced in \cite{Sima2020b}, achieving redundancy
within a factor of four of optimal while maintaining polynomial encoding/decoding
for a fixed number of deletions. These constructions are relevant to
4-ary alphabets used in DNA storage. In \cite{Yajuan-ISIT}, constrained
coding schemes for DNA storage are proposed to reduce synthesis cost
by achieving capacity under runlength and balance constraints, with
polynomial-time algorithms and single insertion/deletion correction.
Also, in \cite{Yajuan-ITW2025}, efficient error-correcting codes
are developed for segmented burst-deletion channels, where each segment
may suffer one burst of deletions.

Overall, the literature presents a rapidly evolving ecosystem of decoding
algorithms, information-theoretic bounds, and code constructions,
all aimed at enabling reliable communication over synchronization-error
channels. The interplay between algorithmic innovations, capacity
approximations, and practical DNA-storage-driven constraints continues
to drive new research directions.

In this paper, we develop a novel analytical framework for evaluating
the FER of finite-state codes over deletion channels. The class of
finite-state codes considered here includes convolutional codes as
a subset. Although previous works on convolutional codes have developed
efficient decoding algorithms for IDS channels, to the best of our
knowledge, analytical performance bounds that can be computed with
reasonable complexity have not been derived. Our main contribution
in this work is to obtain computable upper bounds and approximations
on the FER of finite-state codes over channels with a fixed number
of deletions. We show that the complexity of computing our derived
bounds increases linearly with the code blocklength and quadratically
with the number of code states. We also show how to generalize these
bounds to i.i.d. deletion channels, where each symbol may be deleted
with a certain probability. Since these bounds can be computed efficiently,
they also enable the search for finite-state codes with low FERs;
i.e., they can be employed as effective tools for code design, as
discussed in Section \ref{sec:Code-Design}.

We emphasize that, in theory, the developed approach can be applied
to any code for which a trellis representation exists, including linear
block codes. However, as will be shown in Section \ref{subsec:Computational-complexity},
the computational complexity of our proposed approach increases quadratically
with the number of trellis states. Therefore, we mainly focus on codes
that have a compact trellis representation; in other words, codes
whose encoders can be represented by a state diagram with a limited
number of states. 

\section{System Model and Notation}\label{sec:System-Model}

\begin{figure}
\centering\includegraphics[scale=0.3]{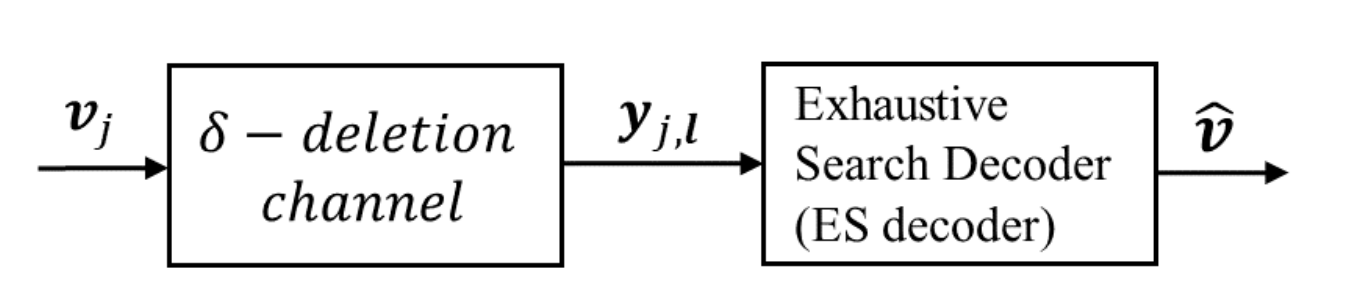}

\caption{Block diagram of the adopted system model.}\label{fig:System-model}
\end{figure}

For integers $i$ and $t\geq i$, let $\left\{ i:t\right\} $ denote
the set $\left\{ i,i+1,\ldots,t\right\} $, and let $\left\{ i:t\right\} ^{N}$
denote the set of all length-$N$ vectors with each entry in $\left\{ i:t\right\} $.
Let $\mathcal{C}$ be a length-$N$ code in $\left\{ 0:3\right\} ^{N}$
with cardinality $|\mathcal{C}|$, where $0,1,2,3$ represent the
four DNA bases. Let $\boldsymbol{v}_{j}$, $j\in\left\{ 1:|\mathcal{C}|\right\} $,
denote a codeword of $\mathcal{C}$ and let $v_{j}^{\left(l\right)}$
denote its $l$-th entry. For an integer $\delta\in\left\{ 1:N\right\} $,
let $\mathcal{L}_{N,\delta}$ denote the collection of all subsets
of $\left\{ 1:N\right\} $ with cardinality $\delta$; i.e.: 
\begin{equation}
\mathcal{L}_{N,\delta}=\left\{ \left(l_{1},\ldots,l_{\delta}\right)\in\left\{ 1:N\right\} ^{\delta}\,\textup{s.t.}\,1\leq l_{1}<\ldots<l_{\delta}\leq N\right\} .\label{eq:L-ordered-set-def}
\end{equation}

Figure \ref{fig:System-model} shows the block diagram of the adopted
system model. We consider the transmission of a codeword $\boldsymbol{v}_{j}\in\mathcal{C}$,
chosen uniformly at random, over a channel that deletes exactly $\delta$
symbols of $\boldsymbol{v}_{j}$, where the deleted positions are
selected uniformly at random, and the remaining symbols are transmitted
error-free. We refer to this channel as the $\delta$-deletion channel.
Let $\mathcal{Y}\left(\boldsymbol{v}_{j},\boldsymbol{l}\right)$ denote
the output of the $\delta$-deletion channel given the codeword $\boldsymbol{v}_{j}$
has been transmitted and the channel has imposed a deletion pattern
$\boldsymbol{l}$. For brevity of notation, we refer to this output
sequence by $\boldsymbol{y}_{j,\boldsymbol{l}}$; i.e., $\boldsymbol{y}_{j,\boldsymbol{l}}=\mathcal{Y}\left(\boldsymbol{v}_{j},\boldsymbol{l}\right)$.
The vector $\boldsymbol{y}_{j,\boldsymbol{l}}$ is decoded by an \textit{exhaustive
search decoder} (ES decoder) that generates a \textit{set of admissible
codewords} and picks one of its members uniformly at random.

To formalize the ES decoding process, we define a function $\mathcal{V}\left(\boldsymbol{\rho},\hat{\boldsymbol{l}},\boldsymbol{u}\right)$
where $\boldsymbol{\rho}\in\left\{ 0:3\right\} ^{N-\delta}$, $\hat{\boldsymbol{l}}\in\mathcal{L}_{N,\delta}$
and $\boldsymbol{u}\in\left\{ 0:3\right\} ^{\delta}$. This function
returns a vector in $\left\{ 0:3\right\} ^{N}$, obtained by inserting
the elements of $\boldsymbol{u}$ into the positions defined by $\hat{\boldsymbol{l}}$
in the $\boldsymbol{\rho}$ vector. For example, if $\boldsymbol{\rho}=\left(0,3,2\right)$,
$\hat{\boldsymbol{l}}=\left(2,4\right)$, and $\boldsymbol{u}=\left(1,0\right)$,
we obtain $\mathcal{V}\left(\boldsymbol{\rho},\hat{\boldsymbol{l}},\boldsymbol{u}\right)=\left(0,\underline{1},3,\underline{0},2\right)$,
where the two symbols $1,0$, inserted at positions $2,4$, are underlined
for clarity. Now, we define the set of admissible codewords as:

\begin{equation}
\mathcal{Z}\left(\boldsymbol{y}_{j,\boldsymbol{l}}\right)=\left\{ \begin{array}{l}
\boldsymbol{v}_{j'}\in\mathcal{C}\,\textup{for which}\,\exists\left(\hat{\boldsymbol{l}},\boldsymbol{u}\right)\\
\textup{s.t.}\,\ensuremath{\mathcal{V}\left(\boldsymbol{y}_{j,\boldsymbol{l}},\hat{\boldsymbol{l}},\boldsymbol{u}\right)}\ensuremath{=\ensuremath{\boldsymbol{v}_{j'}}}
\end{array}\,\right\} .\label{eq:Z_rho_set_general}
\end{equation}
Note that the transmitted codeword $\boldsymbol{v}_{j}$ is in $\mathcal{Z}\left(\boldsymbol{y}_{j,\boldsymbol{l}}\right)$
and is found when $\hat{\boldsymbol{l}}=\boldsymbol{l}$ and $u^{\left(i\right)}=v_{j}^{\left(l_{i}\right)}$
for all $i\in\left\{ 1:\delta\right\} $.

The ES decoder generates the set $\mathcal{Z}\left(\boldsymbol{y}_{j,\boldsymbol{l}}\right)$
and selects one of its elements uniformly at random. This element
is denoted by $\hat{\boldsymbol{v}}$ and is the output of the ES
decoder. Let us define an error event $\mathcal{E}$ as the event
that the transmitted codeword and the decoder's output are not identical,
i.e., the event that $\hat{\boldsymbol{v}}\neq\boldsymbol{v}_{j}$.
Let $\textup{Pr}\left(\mathcal{E}\right)$ denote the probability
of this event, also known as the frame error probability. Also, let
us define $\mathcal{T}_{j,\boldsymbol{l}}$ as the event that $\boldsymbol{v}_{j}$
is transmitted and $v_{j}^{\left(l_{1}\right)}$ through $v_{j}^{\left(l_{\delta}\right)}$
are deleted by the channel, leading to a channel output $\boldsymbol{y}_{j,\boldsymbol{l}}$.
For an integer $d\geq0$, let $\gamma_{d}$ denote the fraction of
$\mathcal{T}_{j,\boldsymbol{l}}$'s for which $|\mathcal{Z}\left(\boldsymbol{y}_{j,\boldsymbol{l}}\right)|=d+1$;
i.e.,

\begin{equation}
\gamma_{d}=\frac{\underset{j,\boldsymbol{l}}{\sum}\boldsymbol{1}_{\left(|\mathcal{Z}\left(\boldsymbol{y}_{j,\boldsymbol{l}}\right)|=d+1\right)}}{|\mathcal{C}|\times{N \choose \delta}},\label{eq:gamma_d_def}
\end{equation}
where $|\mathcal{C}|\times{N \choose \delta}$ is the total number
of events $\mathcal{T}_{j,\boldsymbol{l}}$, for $j\in\left\{ 1:|\mathcal{C}|\right\} $
and $\boldsymbol{l}\in\mathcal{L}_{N,\delta}$, and $\boldsymbol{1}_{\left(|\mathcal{Z}\left(\boldsymbol{y}_{j,\boldsymbol{l}}\right)|=d+1\right)}$
is the indicator function that returns $1$ if $|\mathcal{Z}\left(\boldsymbol{y}_{j,\boldsymbol{l}}\right)|=d+1$
and returns zero otherwise. In the next section, we employ $\gamma_{d}$
to derive bounds on $\textup{Pr}\left(\mathcal{E}\right)$.

\section{Performance Bounds for Arbitrary Codes Over Deletion Channels}\label{sec:Performance-general}

In this section, we derive bounds on $\textup{Pr}\left(\mathcal{E}\right)$
for an arbitrary code $\mathcal{C}$.

Let us begin by defining $\mathcal{R}_{\delta}$ as the set of all
possible channel outputs, i.e., the set of all $\boldsymbol{y}_{j,\boldsymbol{l}}$'s
for $j\in\left\{ 1:|\mathcal{C}|\right\} $ and $\boldsymbol{l}\in\mathcal{L}_{N,\delta}$.
 
\begin{equation}
\mathcal{R}_{\delta}=\left\{ \mathcal{Y}\left(\boldsymbol{v}_{j},\boldsymbol{l}\right)\,\textup{s.t.}\,\boldsymbol{v}_{j}\in\mathcal{C}\,\textup{and}\,\boldsymbol{l}\in\mathcal{L}_{N,\delta}\right\} .\label{eq:R_delta_def}
\end{equation}
Let $\boldsymbol{\rho}_{i}$, $i\in\left\{ 1:|\mathcal{R}_{\delta}|\right\} $
denote the elements of $\mathcal{R}_{\delta}$. Now, define a bipartite
graph $\mathcal{G}_{\delta}\left(\mathcal{C}\right)$ with left nodes
$\boldsymbol{v}_{j}\in\mathcal{C}$ and right nodes $\boldsymbol{\rho}_{i}\in\mathcal{R}_{\delta}$,
where $\boldsymbol{v}_{j}$ is connected to $\boldsymbol{\rho}_{i}$
by an edge, if and only if $\boldsymbol{v}_{j}\in\mathcal{Z}\left(\boldsymbol{\rho}_{i}\right)$.
The degree of a node is defined as the number of edges connected to
that node. Also, we define the embedding number $g_{j,i}$ as the
number of vectors $\boldsymbol{l}\in\mathcal{L}_{N,\delta}$ for which
$\boldsymbol{y}_{j,\boldsymbol{l}}=\boldsymbol{\rho}_{i}$; that is,
\begin{equation}
g_{j,i}=\sum_{\boldsymbol{l}\in\mathcal{L}_{N,\delta}}\boldsymbol{1}_{\left(\boldsymbol{y}_{j,\boldsymbol{l}}=\boldsymbol{\rho}_{i}\right)}.\label{eq:gji}
\end{equation}
Also, let us define a set of joint codeword-deletion patterns, referred
to by the JCD set, as:

\begin{equation}
\mathcal{A}_{\delta}=\left\{ \begin{array}{l}
\left(\boldsymbol{c}_{1},\boldsymbol{c}_{2},\boldsymbol{\lambda}_{1},\boldsymbol{\lambda}_{2}\right)\,\textup{s.t}.\,\boldsymbol{c}_{1},\boldsymbol{c}_{2}\in\mathcal{C}\,\textup{and\,}\\
\boldsymbol{c}_{1}\neq\boldsymbol{c}_{2}\,\textup{and}\,\text{\ensuremath{\mathcal{Y}\left(\boldsymbol{c}_{1},\boldsymbol{\lambda}_{1}\right)=\mathcal{Y}\left(\boldsymbol{c}_{2},\boldsymbol{\lambda}_{2}\right)}}
\end{array}\right\} ,\label{eq:JCD_set}
\end{equation}
where $\boldsymbol{\lambda}_{1},\boldsymbol{\lambda}_{2}\in\mathcal{L}_{N,\delta}$
and $\mathcal{Y}\left(\boldsymbol{c}_{t},\boldsymbol{\lambda}_{t}\right)$,
$t=1,2$, denotes the output of a $\delta$-deletion channel when
codeword $\boldsymbol{c}_{t}$ has been transmitted and the channel
has imposed a deletion pattern $\boldsymbol{\lambda}_{t}$. We refer
to $\boldsymbol{c}_{t},\boldsymbol{\lambda}_{t}$, as a codeword-deletion
pattern pair (CW-DP pair). Note that the set $\mathcal{A}_{\delta}$
is defined in such a way that order matters. That is, if $\left(\boldsymbol{c}_{1},\boldsymbol{c}_{2},\boldsymbol{\lambda}_{1},\boldsymbol{\lambda}_{2}\right)\in\mathcal{A}_{\delta}$,
then $\left(\boldsymbol{c}_{2},\boldsymbol{c}_{1},\boldsymbol{\lambda}_{2},\boldsymbol{\lambda}_{1}\right)$
is also an element of $\mathcal{A}_{\delta}$, but it is treated as
a distinct element. 

The motivation for defining the JCD set $\mathcal{A}_{\delta}$ is
that the error probability $\textup{Pr}\left(\mathcal{E}\right)$
can be bounded in terms of the size of this set, denoted by $|\mathcal{A}_{\delta}|$.
Furthermore, $|\mathcal{A}_{\delta}|$ can be computed efficiently
for finite-state codes, as will be shown in the following sections.
To better observe the connection between $\mathcal{A}_{\delta}$ and
$\textup{Pr}\left(\mathcal{E}\right)$, let $\boldsymbol{r}_{1,N}=\mathcal{Y}\left(\boldsymbol{c}_{1},\boldsymbol{\lambda}_{1}\right)$
and $\boldsymbol{r}_{2,N}=\mathcal{Y}\left(\boldsymbol{c}_{2},\boldsymbol{\lambda}_{2}\right)$,
where the index $N$ in $\boldsymbol{r}_{1,N}$ and $\boldsymbol{r}_{2,N}$
refers to the codeword length. Although keeping this index is not
required in the following discussion, it will become helpful when
we define an STCD process in the next section. From (\ref{eq:JCD_set})
it is clear that $\boldsymbol{r}_{2,N}=\boldsymbol{r}_{1,N}$. Now,
consider the scenario where $\boldsymbol{c}_{1}$ is transmitted,
the deletion pattern $\boldsymbol{\lambda}_{1}$ is imposed by the
channel, and consequently, the vector $\boldsymbol{r}_{1,N}$ is received
at the channel output. Since $\boldsymbol{r}_{2,N}=\boldsymbol{r}_{1,N}$,
we have $\mathcal{Z}\left(\boldsymbol{r}_{1,N}\right)=\mathcal{Z}\left(\boldsymbol{r}_{2,N}\right)$.
Also, we established in Section \ref{sec:System-Model} that the set
of admissible codewords of a received vector always includes the corresponding
transmitted codeword; i.e., $\boldsymbol{c}_{t}\in\mathcal{Z}\left(\boldsymbol{r}_{t,N}\right)$
for $t=1,2$. Hence, we conclude that $\boldsymbol{c}_{2}\in\mathcal{Z}\left(\boldsymbol{r}_{1,N}\right)$;
i.e., $\boldsymbol{c}_{2}$ is one of the possible outputs of the
ES decoder, given $\boldsymbol{c}_{1}$ is transmitted. Using this
observation, we initially understand that there are relations between
$\textup{Pr}\left(\mathcal{E}\right)$ and $|\mathcal{A}_{\delta}|$.
We will prove and formalize these relations in terms of bounds and
approximations in this section.

\begin{figure}
\centering\includegraphics[scale=0.4]{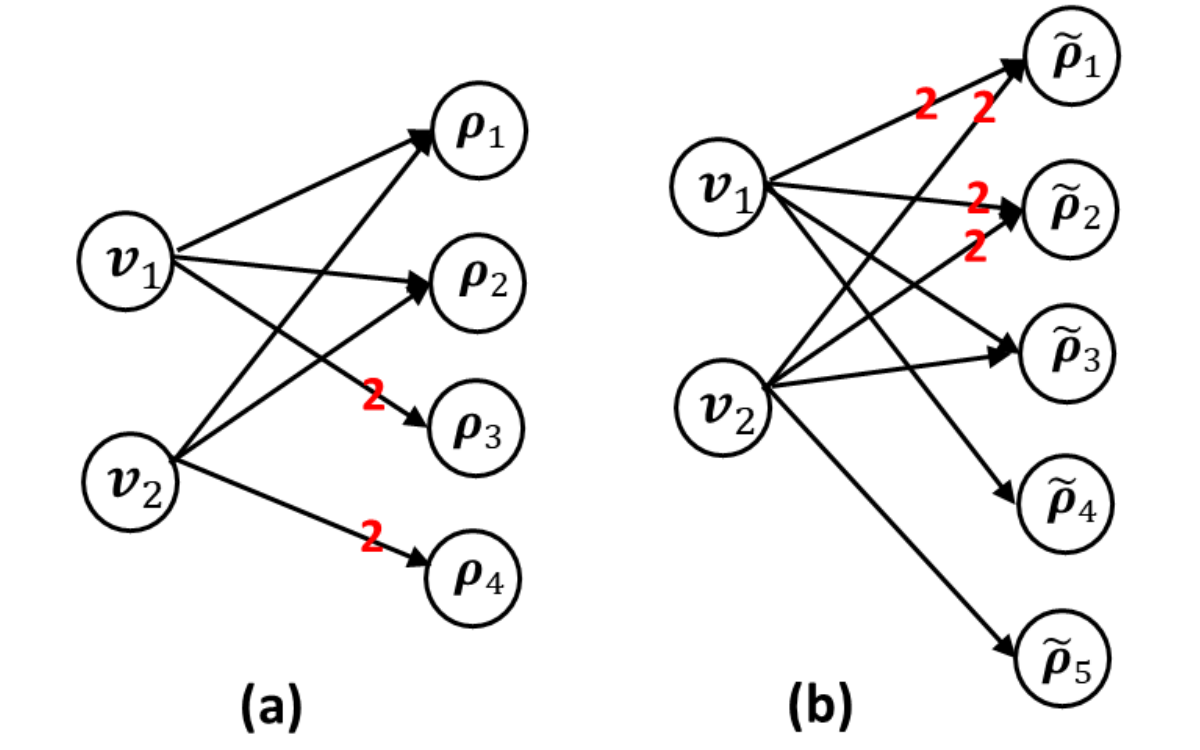}

\caption{Examples of graphs $\mathcal{G}_{1}\left(\mathcal{C}\right)$:(a),
and $\mathcal{G}_{2}\left(\mathcal{C}\right)$:(b), when the code
$\mathcal{C}$ consists of two codewords $\boldsymbol{v}_{1}=\left(0,3,2,2\right)$
and $\boldsymbol{v}_{2}=\left(3,0,2,2\right)$. The right nodes in
$\mathcal{G}_{1}\left(\mathcal{C}\right)$ are $\boldsymbol{\rho}_{1}=\left(0,2,2\right)$,
$\boldsymbol{\rho}_{2}=\left(3,2,2\right)$, $\boldsymbol{\rho}_{3}=\left(0,3,2\right)$,
$\boldsymbol{\rho}_{4}=\left(3,0,2\right)$. The right nodes in $\mathcal{G}_{2}\left(\mathcal{C}\right)$
are $\tilde{\boldsymbol{\rho}}_{1}=\left(3,2\right)$, $\tilde{\boldsymbol{\rho}}_{2}=\left(0,2\right)$,
$\tilde{\boldsymbol{\rho}}_{3}=\left(2,2\right)$, $\tilde{\boldsymbol{\rho}}_{4}=\left(0,3\right)$,
$\tilde{\boldsymbol{\rho}}_{5}=\left(3,0\right)$. If an embedding
number $g_{j,i}$ is greater than one, the corresponding $g_{j,i}$
value is shown on the edge.}\label{fig:Examples-of-graphs}
\end{figure}

Before proceeding, let us provide a toy example to further clarify
the concepts defined above. 
\begin{example}
\label{exa:g-delta}A toy example of the bipartite graph $\mathcal{G}_{\delta}\left(\mathcal{C}\right)$
for a code $\mathcal{C}$ with two codewords $\boldsymbol{v}_{1}=\left(0,3,2,2\right)$
and $\boldsymbol{v}_{2}=\left(3,0,2,2\right)$ and $\delta=1,2$ deletions
is given in Fig.~\ref{fig:Examples-of-graphs}. Let us consider the
graph $\mathcal{G}_{2}\left(\mathcal{C}\right)$ shown in Fig.~\ref{fig:Examples-of-graphs}b.
Consider four sample deletion patterns $\boldsymbol{l}_{1}=\left(1,3\right)$,
$\boldsymbol{l}_{2}=\left(1,4\right)$, $\boldsymbol{l}_{3}=\left(2,3\right)$,
and $\boldsymbol{l}_{4}=\left(2,4\right)$. It is clear that the channel
outputs obtained by imposing $\boldsymbol{l}_{1}$ on $\boldsymbol{v}_{1}$
and $\boldsymbol{l}_{3}$ on $\boldsymbol{v}_{2}$ are identical and
equal to $\tilde{\boldsymbol{\rho}}_{1}=\left(3,2\right)$. Therefore,
by definition, $\left(\boldsymbol{v}_{1},\boldsymbol{v}_{2},\boldsymbol{l}_{1},\boldsymbol{l}_{3}\right)\in\mathcal{A}_{2}$
and $\left(\boldsymbol{v}_{2},\boldsymbol{v}_{1},\boldsymbol{l}_{3},\boldsymbol{l}_{1}\right)\in\mathcal{A}_{2}$.
In general, each of the four codeword--deletion-pattern (CW-DP) pairs
$\left(\boldsymbol{v}_{1},\boldsymbol{l}_{1}\right)$, $\left(\boldsymbol{v}_{1},\boldsymbol{l}_{2}\right)$,
$\left(\boldsymbol{v}_{2},\boldsymbol{l}_{3}\right)$, $\left(\boldsymbol{v}_{2},\boldsymbol{l}_{4}\right)$
leads to the channel output $\tilde{\boldsymbol{\rho}}_{1}$. Therefore,
each of these four CW-DP pairs can serve as the first CW-DP pair in
(\ref{eq:JCD_set}). For each such fixed pair, there exist two possibilities
for the second CW-DP pair with a different codeword. For example,
if the first CW-DP pair is fixed to $\left(\boldsymbol{v}_{1},\boldsymbol{l}_{1}\right)$,
each of $\left(\boldsymbol{v}_{2},\boldsymbol{l}_{3}\right)$ or $\left(\boldsymbol{v}_{2},\boldsymbol{l}_{4}\right)$
may be picked as a second pair. Consequently, there exist $4\times2=8$
elements of $\mathcal{A}_{2}$ corresponding to $\tilde{\boldsymbol{\rho}}_{1}$.
Using similar arguments, it is straightforward to show that there
are eight (two) more elements of $\mathcal{A}_{2}$ corresponding
to the channel output $\tilde{\boldsymbol{\rho}}_{2}$ ($\tilde{\boldsymbol{\rho}}_{3}$).
Therefore, the size of the JCD set for this example is $|\mathcal{A}_{2}|=18.$ 

Also, in this example, the total number of events $\mathcal{T}_{j,\boldsymbol{l}}$
is $|\mathcal{C}|\times{N \choose \delta}=12$ (since $\delta=2$).
According to the embedding numbers $g_{j,i}$ denoted on Fig.~\ref{fig:Examples-of-graphs}b,
there exist ten events $\mathcal{T}_{j,\boldsymbol{l}}$ for which
$\boldsymbol{y}_{j,\boldsymbol{l}}$ is equal to a right node with
degree two (four events yielding $\boldsymbol{y}_{j,\boldsymbol{l}}=\tilde{\boldsymbol{\rho}}_{1}$,
four events yielding $\boldsymbol{y}_{j,\boldsymbol{l}}=\tilde{\boldsymbol{\rho}}_{2}$,
and two events yielding $\boldsymbol{y}_{j,\boldsymbol{l}}=\tilde{\boldsymbol{\rho}}_{3}$).
Therefore, using (\ref{eq:gamma_d_def}), we obtain $\gamma_{1}=\frac{10}{12}$.
Using same line of reasoning, we find $\gamma_{0}=\frac{2}{12},$
and $\gamma_{d}=0$ for all $d\geq2$. 
\end{example}

In the following, we establish bounds on $\textup{Pr}\left(\mathcal{E}\right)$
and $|\mathcal{A}_{\delta}|$ in terms of the $\gamma_{d}$ values.
We then combine these bounds to obtain an upper bound on $\textup{Pr}\left(\mathcal{E}\right)$
solely in terms of $|\mathcal{A}_{\delta}|$. 
\begin{prop}
\label{prop:Pe_upper_bound}$\textup{Pr}\left(\mathcal{E}\right)$
is smaller than or equal to $\frac{1}{2}\sum_{d=1}^{4^{\delta}{N \choose \delta}-1}d\gamma_{d}$. 
\end{prop}
\begin{IEEEproof}
There exist ${N \choose \delta}\times|\mathcal{C}|$ equiprobable
events $\mathcal{T}_{j,\boldsymbol{l}}$, each occurring with probability
$\frac{1}{{N \choose \delta}\times|\mathcal{C}|}$. Therefore, the
number of $\mathcal{T}_{j,\boldsymbol{l}}$'s for which $|\mathcal{Z}\left(\boldsymbol{y}_{j,\boldsymbol{l}}\right)|=d+1$
is $\gamma_{d}{N \choose \delta}|\mathcal{C}|$. Furthermore, it is
clear that for such $\mathcal{T}_{j,\boldsymbol{l}}$'s a decoding
error occurs with a probability $\frac{d}{d+1}$ . Therefore, by using
the law of total probability we obtain: 
\begin{equation}
\begin{array}{ll}
\textup{Pr}\left(\mathcal{E}\right) & =\sum_{j,\boldsymbol{l}}\text{Pr}\left(\mathcal{T}_{j,\boldsymbol{l}}\right)\text{Pr}\left(\mathcal{E}|\mathcal{T}_{j,\boldsymbol{l}}\right)\\
 & =\frac{1}{{N \choose \delta}|\mathcal{C}|}\sum_{j,\boldsymbol{l}}\text{Pr}\left(\mathcal{E}|\mathcal{T}_{j,\boldsymbol{l}}\right)\\
 & =\frac{1}{{N \choose \delta}|\mathcal{C}|}\sum_{d=1}^{4^{\delta}{N \choose \delta}-1}\frac{d}{d+1}\gamma_{d}{N \choose \delta}|\mathcal{C}|\\
 & =\sum_{d=1}^{4^{\delta}{N \choose \delta}-1}\frac{d}{d+1}\gamma_{d}
\end{array}\label{eq:Pr_E_delta}
\end{equation}
The upper limit $4^{\delta}{N \choose \delta}-1$ has been set by
noting that there exist $4^{\delta}{N \choose \delta}$ vectors $\left(\hat{\boldsymbol{l}},\boldsymbol{u}\right)\in\mathcal{L}_{N,\delta}\times\left\{ 0:3\right\} ^{\delta}$.
Therefore, according to (\ref{eq:Z_rho_set_general}) we have $|\mathcal{Z}\left(\boldsymbol{y}_{j,\boldsymbol{l}}\right)|\leq4^{\delta}{N \choose \delta}$.
Subsequently, from (\ref{eq:gamma_d_def}) we conclude that $\gamma_{d}=0$
for all $d>4^{\delta}{N \choose \delta}-1$. Also, since for $d=0$,
$\textup{Pr}\left(\mathcal{E}|\mathcal{T}_{j,\boldsymbol{l}}\right)=0$,
the sum starts from $d=1$. Using (\ref{eq:Pr_E_delta}) and by noting
that $\frac{1}{d+1}\leq\frac{1}{2}$ for all $d\geq1$, we obtain:
\begin{equation}
\textup{Pr}\left(\mathcal{E}\right)\leq\frac{1}{2}\sum_{d=1}^{4^{\delta}{N \choose \delta}-1}d\gamma_{d}\label{eq:Pe_ub_fixed_del}
\end{equation}
\end{IEEEproof}
Note that the $\gamma_{d}$ values can be found by running an exhaustive
search that generates vectors $\boldsymbol{y}_{j,\boldsymbol{l}}$
for all ${N \choose \delta}|\mathcal{C}|$ possible combinations of
$\left(j,\boldsymbol{l}\right)$ and finds $\mathcal{R}_{\delta}$
as the set of all distinct $\boldsymbol{y}_{j,\boldsymbol{l}}$'s.
One may find the degree of each vector $\boldsymbol{\rho}_{i}\in\mathcal{R}_{\delta}$
as the number of indices $j$ for which there exists at least one
deletion pattern $\boldsymbol{l}$ such that $\boldsymbol{y}_{j,\boldsymbol{l}}=\boldsymbol{\rho}_{i}$.
This gives $|\mathcal{Z}\left(\boldsymbol{y}_{j,\boldsymbol{l}}\right)|$
for all generated vectors $\boldsymbol{y}_{j,\boldsymbol{l}}$. Now,
for each $d\geq0$, one may count the total number of $\boldsymbol{y}_{j,\boldsymbol{l}}$'s
for which $|\mathcal{Z}\left(\boldsymbol{y}_{j,\boldsymbol{l}}\right)|=d+1$
and divide this number by ${N \choose \delta}|\mathcal{C}|$ to obtain
$\gamma_{d}$. Since the computational complexity of this approach
increases by a factor of $|\mathcal{C}|$, direct computation of the
$\gamma_{d}$ values becomes prohibitive for moderate to large blocklength
codes. Therefore, we instead derive a bound on $\textup{Pr}\left(\mathcal{E}\right)$
in terms of the size of the JCD set, denoted by $|\mathcal{A}_{\delta}|$.
Specifically, we derive a bound on $|\mathcal{A}_{\delta}|$ in the
following proposition and combine it with the bound derived in Proposition
\ref{prop:Pe_upper_bound}, thereby eliminating the $\gamma_{d}$
values and obtaining an upper bound on $\textup{Pr}\left(\mathcal{E}\right)$
solely in terms of $|\mathcal{A}_{\delta}|$. Unlike the $\gamma_{d}$
values, which cannot be computed efficiently, $|\mathcal{A}_{\delta}|$
can be computed with reasonable complexity, as will be shown in the
following sections. 
\begin{prop}
\label{prop:A_delta_lower_bound}$|\mathcal{A}_{\delta}|$ is greater
than or equal to $\sum_{d=1}^{4^{\delta}{N \choose \delta}-1}d\gamma_{d}{N \choose \delta}|\mathcal{C}|$. 
\end{prop}
\begin{IEEEproof}
If a pair $\left(j,\boldsymbol{l}\right)$ satisfies $|\mathcal{Z}\left(\boldsymbol{y}_{j,\boldsymbol{l}}\right)|=d+1$,
then there exist at least $d$ codeword-deletion pattern pairs $\boldsymbol{v}_{j'},\boldsymbol{l}'$
such that $\boldsymbol{v}_{j'}\neq\boldsymbol{v}_{j}$ and $\left(\boldsymbol{v}_{j},\boldsymbol{v}_{j'},\boldsymbol{l},\boldsymbol{l}'\right)\in\mathcal{A}_{\delta}$
. Before proceeding to show this, let us clarify the connection between
the notation employed to formally define the JCD set in (\ref{eq:JCD_set})
and the notation that we use throughout this proof. Recall that $\mathcal{Y}\left(\boldsymbol{c}_{1},\boldsymbol{\lambda}_{1}\right)$
in (\ref{eq:JCD_set}) denotes the output of the $\delta$-deletion
channel when the codeword $\boldsymbol{c}_{1}$ is transmitted and
the deletion pattern $\boldsymbol{\lambda}_{1}$ is imposed by the
channel. Also, recall that when $\boldsymbol{c}_{1}$ is equal to
the $j$-th codeword in $\mathcal{C}$, denoted by $\boldsymbol{v}_{j}$,
and $\boldsymbol{\lambda}_{1}=\boldsymbol{l}$, we simply denote the
channel output by $\boldsymbol{y}_{j,\boldsymbol{l}}=\mathcal{Y}\left(\boldsymbol{v}_{j},\boldsymbol{l}\right)$.
Similarly, when $\boldsymbol{c}_{2}$ and $\boldsymbol{\lambda}_{2}$
employed in (\ref{eq:JCD_set}) are equal to $\boldsymbol{v}_{j'}$
and $\boldsymbol{l}'$, the channel output is simply denoted by $\boldsymbol{y}_{j',\boldsymbol{l}'}$.
Therefore, when the two codewords and the two deletion patterns $\left(\boldsymbol{c}_{1},\boldsymbol{c}_{2},\boldsymbol{\lambda}_{1},\boldsymbol{\lambda}_{2}\right)$
employed in (\ref{eq:JCD_set}) are equal to $\left(\boldsymbol{v}_{j},\boldsymbol{v}_{j'},\boldsymbol{l},\boldsymbol{l}'\right)$,
the condition $\mathcal{Y}\left(\boldsymbol{c}_{1},\boldsymbol{\lambda}_{1}\right)=\mathcal{Y}\left(\boldsymbol{c}_{2},\boldsymbol{\lambda}_{2}\right)$
can simply be written as $\boldsymbol{y}_{j,\boldsymbol{l}}=\boldsymbol{y}_{j',\boldsymbol{l}'}$.

Now, for a fixed $\left(j,\boldsymbol{l}\right)$ satisfying $|\mathcal{Z}\left(\boldsymbol{y}_{j,\boldsymbol{l}}\right)|=d+1$,
let $i$ be the unique index in $\left\{ 1:|\mathcal{R}_{\delta}|\right\} $
such that $\boldsymbol{\rho}_{i}=\boldsymbol{y}_{j,\boldsymbol{l}}$.
Clearly, $\boldsymbol{\rho}_{i}$ is connected to $\boldsymbol{v}_{j}$
in the bipartite graph $\mathcal{G}_{\delta}\left(\mathcal{C}\right)$.
Also, since $|\mathcal{Z}\left(\boldsymbol{\rho}_{i}\right)|=|\mathcal{Z}\left(\boldsymbol{y}_{j,\boldsymbol{l}}\right)|=d+1$,
the degree of $\boldsymbol{\rho}_{i}$ is $d+1$; that is, it is also
connected to $d$ other codewords $\boldsymbol{v}_{j'}\neq\boldsymbol{v}_{j}$.
For each such codeword $\boldsymbol{v}_{j'}$, there exists at least
one deletion pattern specified by a vector $\boldsymbol{l}'$ such
that $\boldsymbol{y}_{j',\boldsymbol{l}'}=\boldsymbol{\rho}_{i}=\boldsymbol{y}_{j,\boldsymbol{l}}$
(the actual number of such vectors $\boldsymbol{l}'$ is the embedding
number $g_{j',i}$). In conclusion, corresponding to each pair $\left(j,\boldsymbol{l}\right)$
satisfying $|\mathcal{Z}\left(\boldsymbol{y}_{j,\boldsymbol{l}}\right)|=d+1$,
there exist at least $d$ pairs $\left(j',\boldsymbol{l}'\right)$
such that $j'\neq j$ and $\boldsymbol{y}_{j',\boldsymbol{l}'}=\boldsymbol{y}_{j,\boldsymbol{l}}$.
Therefore, there exist at least $d$ elements $\left(\boldsymbol{v}_{j},\boldsymbol{v}_{j'},\boldsymbol{l},\boldsymbol{l}'\right)\in\mathcal{A}_{\delta}$
corresponding to this fixed $\left(j,\boldsymbol{l}\right)$. Now,
by noting that there exist $\gamma_{d}{N \choose \delta}|\mathcal{C}|$
events $\mathcal{T}_{j,\boldsymbol{l}}$, i.e., $\gamma_{d}{N \choose \delta}|\mathcal{C}|$
pairs $\left(j,\boldsymbol{l}\right)$, for which $|\mathcal{Z}\left(\boldsymbol{y}_{j,\boldsymbol{l}}\right)|=d+1$,
we obtain: 
\begin{equation}
|\mathcal{A}_{\delta}|\geq\sum_{d=1}^{4^{\delta}{N \choose \delta}-1}d\gamma_{d}{N \choose \delta}|\mathcal{C}|,\label{eq:A_delta_lb}
\end{equation}
where the upper limit $4^{\delta}{N \choose \delta}-1$ is justified
in Proposition \ref{prop:Pe_upper_bound}. 
\end{IEEEproof}
Using (\ref{eq:Pe_ub_fixed_del}) and (\ref{eq:A_delta_lb}) we derive
an upper bound on $Pr\left(\mathcal{E}\right)$ as follows: 
\begin{equation}
\textup{Pr}\left(\mathcal{E}\right)\leq\frac{|\mathcal{A}_{\delta}|}{2{N \choose \delta}|\mathcal{C}|}.\label{eq:Pe_A_ub_fixed_del}
\end{equation}

We also note that the lower bound on $|\mathcal{A}_{\delta}|$ given
in (\ref{eq:A_delta_lb}), is not tight due to the fact that we bounded
all the embedding numbers $g_{j',i}$ by $1$. A more accurate approach
may be to employ an approximation as: 
\begin{equation}
|\mathcal{A}_{\delta}|\approx\sum_{d=1}^{4^{\delta}{N \choose \delta}-1}\overline{g}d\gamma_{d}{N \choose \delta}|\mathcal{C}|,\label{eq:A_delta_approx}
\end{equation}
where $\overline{g}$ is the average embedding number defined as the
sum of all embedding numbers divided by the total number of edges
on the graph. Using (\ref{eq:Pe_ub_fixed_del}) and (\ref{eq:A_delta_approx})
we obtain an approximation of $Pr\left(\mathcal{E}\right)$ as follows:
\begin{equation}
\text{Pr}\left(\mathcal{E}\right)\approx\frac{|\mathcal{A}_{\delta}|}{2\overline{g}{N \choose \delta}|\mathcal{C}|}.\label{eq:Pe_approx}
\end{equation}

Although the right-hand side of (\ref{eq:Pe_approx}) does not yield
a provable upper bound on $Pr\left(\mathcal{E}\right)$, it provides
estimates that are closer to the simulation results than the upper
bound given in (\ref{eq:Pe_A_ub_fixed_del}), as will be shown in
Section \ref{sec:Numerical-Results}.

The above bound and estimate are valid for any code over a deletion
channel. However, their evaluation requires evaluation of the cardinality
of the JCD set, $|\mathcal{A}_{\delta}|$. In the next section we
show that when $\mathcal{C}$ is a finite-state code, e.g., a convolutional
code, it is possible to find the exact value of $|\mathcal{A}_{\delta}|$
and evaluate the upper bound given in (\ref{eq:Pe_A_ub_fixed_del}).
We also derive an analytical approximation for $\overline{g}$ for
finite-state codes. This enables us to evaluate the approximation
of $Pr\left(\mathcal{E}\right)$ given in (\ref{eq:Pe_approx}).

\subsection{Extension to i.i.d. Deletion Channels}\label{subsec:Extension-to-i.i.d.}

The above analysis can be readily extended for independent and identically
distributed (i.i.d.) deletion channels for which each symbol is independently
deleted with probability $p_{d}$ and is retained with probability
$1-p_{d}$. The following proposition gives an upper bound on the
frame error rate for i.i.d. deletion channels. 
\begin{prop}
\label{prop:Pe_iid}The frame error rate for i.i.d. deletion channels,
denoted by $P_{e,iid}$, satisfies the following inequality: 
\begin{equation}
\textup{P}_{e,iid}\leq\stackrel[\delta=0]{N}{\sum}p_{d}^{\delta}\left(1-p_{d}\right)^{N-\delta}\frac{|\mathcal{A}_{\delta}|}{2|\mathcal{C}|}.\label{eq:Pe_iid}
\end{equation}
\end{prop}
\begin{IEEEproof}
It is clear that if we multiply the probability of observing $\delta$
deletions by the upper bound value $\frac{|\mathcal{A}_{\delta}|}{2{N \choose \delta}|\mathcal{C}|}$
given in (\ref{eq:Pe_A_ub_fixed_del}), and sum over $\delta$, we
obtain an upper bound on $P_{e,iid}$. Since the probability of observing
$\delta$ deletions in an i.i.d. deletion channel is ${N \choose \delta}p_{d}^{\delta}\left(1-p_{d}\right)^{N-\delta}$,
multiplying it by $\frac{|\mathcal{A}_{\delta}|}{2{N \choose \delta}|\mathcal{C}|}$
gives the right hand side of (\ref{eq:Pe_iid}). 
\end{IEEEproof}

\section{Derivation of the Cardinality of the JCD Set for Finite-State Codes}\label{sec:Analysis-for-Concatenated}

In Section \ref{sec:Performance-general} we derived bounds and approximations
for the frame error probability, $Pr\left(\mathcal{E}\right)$, in
terms of the cardinality of the JCD set, $|\mathcal{A}_{\delta}|$.
In this section, we show that the exact value of $|\mathcal{A}_{\delta}|$
can be determined when $\mathcal{C}$ is a code whose encoder can
be represented by a finite-state machine.{} These codes are referred
to as finite-state codes \cite{Pollara1988}. Specifically, we assume
that $\mathcal{C}$ has $M$ states denoted by $S_{m}$, $m\in\left\{ 0:M-1\right\} $,
and each state transition results in a 4-ary output symbol. Therefore,
a length-$N$ codeword can be generated by $N$ consecutive state
transitions.

\subsection{The STCD Process}\label{subsec:STCD-process}

Let us consider a process in which two codewords $\boldsymbol{c}_{1},\boldsymbol{c}_{2}\in\mathcal{C}$
that are generated by two identical finite-state encoders (Enc-1 and
Enc-2) are simultaneously transmitted over two $\delta$-deletion
channels (Ch-1 and Ch-2) that impose deletion patterns $\boldsymbol{\lambda}_{1}$
and $\boldsymbol{\lambda}_{2}$. We refer to this process as an STCD
process and denote it by the four-tuple $\left(\boldsymbol{c}_{1},\boldsymbol{c}_{2},\boldsymbol{\lambda}_{1},\boldsymbol{\lambda}_{2}\right)$.
Let us define $N$ transmission steps, steps numbered $1$ through
$N$, and $N+1$ stages, stages numbered $0$ through $N$, corresponding
to this STCD process. At the $n$-th transmission step, Enc-1 and
Enc-2 transmit their $n$-th encoded symbols, denoted by $c_{1}^{\left(n\right)}$
and $c_{2}^{\left(n\right)}$, over Ch-1 and Ch-2, respectively. After
completing the $n$-th transmission step, the STCD process reaches
its $n$-th stage. Let $\boldsymbol{r}_{1,n}$ and $\boldsymbol{r}_{2,n}$
denote the output sequences of Ch-1 and Ch-2 after completing the
$n$-th transmission step. 

Also, let us define channel states $\theta_{1}^{\left(n\right)},\theta_{2}^{\left(n\right)}\in\left\{ 0:\delta\right\} $
corresponding to Ch-1 and Ch-2, where $\theta_{t}^{\left(n\right)}$,
$t=1,2$ denotes the number of deletions imposed by Ch-$t$ during
the first $n$ transmission steps. For example, if $N=5$, $\delta=2$,
and Ch-1 imposes a deletion pattern $\boldsymbol{\lambda}_{1}=\left(2,4\right)$,
then the channel state values $\theta_{1}^{\left(n\right)}$ for $n=1,2,3,4,5$
are $0,1,1,2,2$, respectively. We note that the defined channel state
is very similar to the drift variable defined in \cite{Davey2001}
and later employed in several works, including \cite{Maarouf2023}.
The drift variable is defined for the general case of IDS channels
that allow both insertions and deletions, such that its value at a
given stage is equal to the number of insertions minus the number
of deletions imposed by the channel up to that stage. In the case
of our $\delta$-deletion channel, the value of the drift variable
over Ch-t, $t=1,2$, at stage $n$ is $-\theta_{t}^{\left(n\right)}$.
We also note that when there is no risk of confusion, the dependence
of $\theta_{t}^{\left(n\right)}$ on the stage number, $n$, is omitted
for brevity of notation; i.e., the channel states are simply denoted
as $\theta_{1},\theta_{2}$.

Since Ch-1 and Ch-2 impose their deletions at possibly different transmission
steps, their outputs at stage $n$, denoted by $\boldsymbol{r}_{1,n}$
and $\boldsymbol{r}_{2,n}$, may have different lengths. Specifically,
one of the outputs is $|\theta_{1}-\theta_{2}|$ symbols longer. Let
us define a vector $\boldsymbol{q}$ of length $\delta$ such that
its first $|\theta_{1}-\theta_{2}|$ elements keep the last $|\theta_{1}-\theta_{2}|$
symbols of the longer channel output, and its remaining elements are
fixed to zero. For example, assume that $\delta=4$ and at the $n$-th
stage, Ch-1 and Ch-2 are at states $\theta_{1}=3$ and $\theta_{2}=1$.
Also, assume that the channel output sequences up to this stage are
$\boldsymbol{r}_{1,n}=\left(3,2,1\right)$ and $\boldsymbol{r}_{2,n}=\left(2,2,3,1,3\right)$.
Then, $\boldsymbol{q}$ is a length-$4$ vector whose first $|\theta_{1}-\theta_{2}|=2$
elements keep the last $2$ symbols of the longer output sequence,
$\boldsymbol{r}_{2,n}$; i.e., $\boldsymbol{q}=\left(1,3,0,0\right)$.

Using the above defined vector $\boldsymbol{q}$ and the defined channel
states $\theta_{1},\theta_{2}$, we define a Joint Encoder-Channel
state (JEC state) corresponding to an STCD process, as follows. 
\begin{defn}
\label{def:JEC}Consider an STCD process for which at a certain stage
numbered $n$, Enc-1, Enc-2, Ch-1, and Ch-2 are at states $S_{m_{1}}$,
$S_{m_{2}}$, $\theta_{1}$ and $\theta_{2}$, respectively. Then,
at stage $n$, the STCD process is at a JEC state\textbf{ }of $\left(m_{1},m_{2},\theta_{1},\theta_{2},\boldsymbol{q}\right)$,
where $\boldsymbol{q}\in\left\{ 0:3\right\} ^{\delta}$ is defined
such that its first $|\theta_{1}-\theta_{2}|$ elements keep the last
$|\theta_{1}-\theta_{2}|$ symbols of the longer channel output, $\boldsymbol{r}_{1,n}$
or $\boldsymbol{r}_{2,n}$, and its remaining elements are fixed to
zero. 
\end{defn}
\begin{example}
\label{exa:STCD}Consider a two-state convolutional code with a generator
polynomial $G\left(X\right)=\left[1,1+X\right]$ where $X$ denotes
the unit delay operator. Let $S_{0}=0$ and $S_{1}=1$ denote the
two states of this code. Take two codewords generated by feeding two
binary input sequences $0110$ and $1010$ to two identical encoders,
Enc-1 and Enc-2, with generator polynomials $G\left(X\right)$ given
above. These codewords are transmitted over two $1$-deletion channels,
Ch-1 and Ch-2, where Ch-1 deletes the second symbol and Ch-2 deletes
the fourth symbol of their corresponding codewords. If both Enc-1
and Enc-2 start from state $S_{0}$, at stages numbered one through
four, Enc-1 is at states $S_{0},S_{1},S_{1},S_{0}$ and Enc-2 is at
states $S_{1},S_{0},S_{1},S_{0}$, respectively. Also, the 2-bit output
symbols generated by Enc-1 and Enc-2 at transmission steps one through
four are $00,11,10,01$ and $11,01,11,01$, respectively. These outputs
can be shown as codewords $\boldsymbol{c}_{1}=\left(0,3,2,1\right)$
and $\boldsymbol{c}_{2}=\left(3,1,3,1\right)$, assuming the mapping
00 to $0$, 01 to $1$, 10 to $2$, and 11 to $3$, respectively.
Table \ref{tab:JEC-states-visited} shows the deletion channel outputs
and the JEC states visited by the STCD process at different stages.
Observe that at the second stage, $\boldsymbol{r}_{2,n}$ is one symbol
longer than $\boldsymbol{r}_{1,n}$; therefore, its last entry, that
is $1$, is stored in $\boldsymbol{q}$ and the STCD process reaches
a JEC state of $\left(1,0,1,0,1\right)$. Also, at the fourth stage,
$\boldsymbol{r}_{1,n}$ and $\boldsymbol{r}_{2,n}$ have the same
length; therefore, $\boldsymbol{q}$ is fixed to zero and the STCD
process reaches a JEC state of $\left(0,0,1,1,0\right)$. Also note
that since in this example $\delta=1$, the vector $\boldsymbol{q}$
only has one element in this case.

\begin{table}
\caption{JEC states visited by the STCD process specified in Example \ref{exa:STCD},
and the corresponding channel outputs. Index $n$ denotes the stage
number.}\label{tab:JEC-states-visited}

\centering%
\begin{tabular}{|l|l|l|l|l|l|l|l|}
\hline 
$n$  & $m_{1}$  & $m_{2}$  & $\theta_{1}$  & $\theta_{2}$  & $\boldsymbol{q}$  & $\boldsymbol{r}_{1,n}$  & $\boldsymbol{r}_{2,n}$\tabularnewline
\hline 
\hline 
$0$  & $0$  & $0$  & $0$  & $0$  & $0$  & -  & -\tabularnewline
\hline 
$1$  & $0$  & $1$  & $0$  & $0$  & $0$  & $\left(0\right)$  & $\left(3\right)$\tabularnewline
\hline 
$2$  & $1$  & $0$  & $1$  & $0$  & $1$  & $\left(0\right)$  & $\left(3,1\right)$\tabularnewline
\hline 
$3$  & $1$  & $1$  & $1$  & $0$  & $3$  & $\left(0,2\right)$  & $\left(3,1,3\right)$\tabularnewline
\hline 
$4$  & $0$  & $0$  & $1$  & $1$  & $0$  & $\left(0,2,1\right)$  & $\left(3,1,3\right)$\tabularnewline
\hline 
\end{tabular}
\end{table}
\end{example}

\subsection{Relation Between the STCD Process and the JCD Set }\label{subsec:Relation-Between-the}

An STCD process denoted by a 4-tuple $\left(\boldsymbol{c}_{1},\boldsymbol{c}_{2},\boldsymbol{\lambda}_{1},\boldsymbol{\lambda}_{2}\right)$
corresponds to an element of the JCD set $\mathcal{A}_{\delta}$ defined
in (\ref{eq:JCD_set}), if and only if the conditions $\boldsymbol{c}_{1}\neq\boldsymbol{c}_{2}$
and $\boldsymbol{r}_{1,N}=\boldsymbol{r}_{2,N}$ are jointly satisfied.
This follows from (\ref{eq:JCD_set}) and the fact that $\boldsymbol{r}_{t,N}$
is the output of Ch-$t$ after all $N$ symbols of codeword $\boldsymbol{c}_{t}$
are transmitted; i.e., $\boldsymbol{r}_{t,N}=\mathcal{Y}\left(\boldsymbol{c}_{t},\boldsymbol{\lambda}_{t}\right)$,
for $t=1,2$. Therefore, $|\mathcal{A}_{\delta}|$ is equal to the
number of STCD processes that jointly satisfy the two conditions $\boldsymbol{c}_{1}\neq\boldsymbol{c}_{2}$
and $\boldsymbol{r}_{1,N}=\boldsymbol{r}_{2,N}$. In the following,
we show that these two conditions are equivalent to conditions (i)
and (ii) derived at the end of this subsection. The benefit of employing
conditions (i) and (ii) is that they can be verified using a JEC trellis
diagram defined in the next subsection, making it possible to efficiently
compute $|\mathcal{A}_{\delta}|$ using a JEC trellis.

Let us begin by defining a\textit{ prefix-Hamming distance} between
the vectors $\boldsymbol{r}_{1,n}$ and $\boldsymbol{r}_{2,n}$ as
the Hamming distance between the shorter vector and the truncated
longer vector. We denote this distance by $\textup{d}_{\textup{PH}}\left(\boldsymbol{r}_{1,n},\boldsymbol{r}_{2,n}\right)$.
For example, when $\boldsymbol{r}_{1,n}=\left(3,2,1\right)$ and $\boldsymbol{r}_{2,n}=\left(2,2,3,1,3\right)$,
we truncate $\boldsymbol{r}_{2,n}$ as $\left(2,2,3\right)$, and
find the Hamming distance of this truncated vector with $\boldsymbol{r}_{1,n}$
as $2$; i.e., $\textup{d}_{\textup{PH}}\left(\boldsymbol{r}_{1,n},\boldsymbol{r}_{2,n}\right)=2$.
Also, let us define $\Delta_{n}$ as the increment in the prefix-Hamming
distance of channel outputs at the $n$-th transmission step; i.e.,
\begin{equation}
\Delta_{n}=\textup{d}_{\textup{PH}}\left(\boldsymbol{r}_{1,n},\boldsymbol{r}_{2,n}\right)-\textup{d}_{\textup{PH}}\left(\boldsymbol{r}_{1,n-1},\boldsymbol{r}_{2,n-1}\right).\label{eq:Delta_n_def}
\end{equation}
In other words, $\Delta_{n}\in\left\{ 0,1\right\} $ determines whether
the prefix-Hamming distance between the two channel outputs increases
when the STCD process transitions from stage $n-1$ to stage $n$.

Now, we show that a necessary and sufficient condition for $\boldsymbol{r}_{1,N}=\boldsymbol{r}_{2,N}$
is that $\textup{d}_{\textup{PH}}\left(\boldsymbol{r}_{1,n},\boldsymbol{r}_{2,n}\right)=0$
for all $n\in\left\{ 1:N\right\} $, i.e., $\Delta_{n}=0$ for all
$n$. To show the sufficiency of this condition, we let $n=N$ to
find $\textup{d}_{\textup{PH}}\left(\boldsymbol{r}_{1,N},\boldsymbol{r}_{2,N}\right)=0$.
Since $\boldsymbol{r}_{1,N},\boldsymbol{r}_{2,N}$ both have length
$N-\delta$, their prefix-Hamming distance is equal to their Hamming
distance; i.e., we have $\textup{d}_{\textup{H}}\left(\boldsymbol{r}_{1,N},\boldsymbol{r}_{2,N}\right)=0$,
equivalently, $\boldsymbol{r}_{1,N}=\boldsymbol{r}_{2,N}$. The necessity
of the condition can be proved by contradiction as follows. Assume
that there exists an $n\leq N$ for which $\textup{d}_{\textup{PH}}\left(\boldsymbol{r}_{1,n},\boldsymbol{r}_{2,n}\right)\neq0$
but $\boldsymbol{r}_{1,N}=\boldsymbol{r}_{2,N}$. Since $\textup{d}_{\textup{PH}}\left(\boldsymbol{r}_{1,n},\boldsymbol{r}_{2,n}\right)\neq0$,
there exists at least one location $i\leq n$ for which $r_{1,n}^{\left(i\right)}\neq r_{2,n}^{\left(i\right)}$.
Since $r_{1,N}^{\left(i\right)}=r_{1,n}^{\left(i\right)}$ and $r_{2,N}^{\left(i\right)}=r_{2,n}^{\left(i\right)}$,
this implies that $r_{1,N}^{\left(i\right)}\neq r_{2,N}^{\left(i\right)}$;
i.e., $\boldsymbol{r}_{1,N}\neq\boldsymbol{r}_{2,N}$.

From the above discussions we conclude that an STCD process corresponds
to an element in $\mathcal{A}_{\delta}$ if and only if the following
conditions are jointly satisfied:

(i) $\Delta_{n}=0$ for all $n\in\left\{ 1:N\right\} $, where $\Delta_{n}$
is defined in (\ref{eq:Delta_n_def});

(ii) $\exists n\in\left\{ 1:N\right\} \,\textup{such that }c_{1}^{\left(n\right)}\neq c_{2}^{\left(n\right)}$.

The second condition ensures that the two codewords $\boldsymbol{c}_{1}$
and $\boldsymbol{c}_{2}$ are not identical.

In the next subsection we define a trellis diagram that enables counting
the number of STCD processes jointly satisfying conditions (i) and
(ii), and thus determination of the cardinality $|\mathcal{A}_{\delta}|$.

\subsection{The JEC Trellis Diagram}\label{subsec:The-JEC-Trellis}

In the previous subsection, we observed that the cardinality of the
set $\mathcal{A}_{\delta}$ is equal to the number of STCD processes
for which conditions (i) and (ii) are jointly satisfied. Also, in
Section \ref{subsec:STCD-process} we established that at each stage
the STCD process is in a JEC state defined in Definition \ref{def:JEC}.
Therefore, it is clear that every STCD process can be represented
by a path over a trellis diagram consisting of the JEC states and
spanning over $N$ time steps. We refer to this trellis diagram by
the JEC trellis. 

Let $\mathcal{H}$ denote the set of all JEC states and let $\boldsymbol{H}_{0},\boldsymbol{H}_{1},\ldots$
denote its elements. For simplicity, we let $\boldsymbol{H}_{0}=\left(0,0,0,0,\boldsymbol{0}_{\delta}\right)$;
i.e., we define $\boldsymbol{H}_{0}$ as the JEC state where both
encoders are at state $S_{0}$ and no deletion has occurred over Ch-1
and Ch-2 ($\boldsymbol{0}_{\delta}$ denotes an all-zero vector of
length $\delta$). We assume that all the STCD processes are initially
at the JEC state $\boldsymbol{H}_{0}$.

Consider an STCD process that is at JEC states $\boldsymbol{H}_{k'}=\left(m'_{1},m'_{2},\theta'_{1},\theta'_{2},\boldsymbol{q}'\right)$
and $\boldsymbol{H}_{k}=\left(m_{1},m_{2},\theta_{1},\theta_{2},\boldsymbol{q}\right)$,
$k',k\in\left\{ 0:|\mathcal{H}|-1\right\} $, before and after the
$n$-th transmission step, i.e., at stages $n-1$ and $n$, respectively.
The path corresponding to this STCD process includes the branch that
connects $\boldsymbol{H}_{k'}$ to $\boldsymbol{H}_{k}$ at the $n$-th
time step on the JEC trellis. For all STCD processes $\left(\boldsymbol{c}_{1},\boldsymbol{c}_{2},\boldsymbol{\lambda}_{1},\boldsymbol{\lambda}_{2}\right)$
whose corresponding paths share this branch, the $n$-th symbols of
the first and the second codewords are $c_{1}^{\left(n\right)}=a_{1}\left(k',k\right)$,
and $c_{2}^{\left(n\right)}=a_{2}\left(k',k\right)$; where $a_{t}\left(k',k\right)$,
$t=1,2$, denotes the symbol generated by the finite state encoder
of code $\mathcal{C}$, when the encoder transitions from state $S_{m'_{t}}$
to state $S_{m_{t}}$. Also, we will show later that the increment
in the prefix-Hamming distance between the two channel outputs at
the $n$-th transmission step, defined in (\ref{eq:Delta_n_def}),
is the same for all such STCD processes. Therefore, we may denote
this increment by $\Delta_{n}\left(k',k\right)$. Now, let us define
a branch gain corresponding to this branch as follows: 
\begin{equation}
\phi_{n}\left(k',k\right)=\begin{cases}
\begin{array}{cc}
D & ;\Delta_{n}\left(k',k\right)=0\,\textup{,\,}a_{1}\left(k',k\right)\neq a_{2}\left(k',k\right)\\
1 & ;\Delta_{n}\left(k',k\right)=0\,\textup{,\,}a_{1}\left(k',k\right)=a_{2}\left(k',k\right)\\
0; & \textup{\ensuremath{\Delta_{n}\left(k',k\right)\neq0}}
\end{array}\end{cases}\label{eq:phi_kk_def}
\end{equation}
where $D$ is a dummy variable. Figure \ref{fig:Transitions-from-state}
illustrates three example state transitions along with their corresponding
transition gains, $\phi_{n}\left(k',k\right)$, for a specific setup,
as explained in detail in Example \ref{exa:toy-example}.

Next, let us consider an STCD process $\left(\boldsymbol{c}_{1},\boldsymbol{c}_{2},\boldsymbol{\lambda}_{1},\boldsymbol{\lambda}_{2}\right)$
that visits the JEC states $\boldsymbol{H}_{k_{0}}$, $\boldsymbol{H}_{k_{1}}$,
..., $\boldsymbol{H}_{k_{N}}$ at stages numbered $0$ through $N$.
In other words, at stage $n$ the process is in the JEC state $\boldsymbol{H}_{k_{n}}$
for some $k_{n}\in\left\{ 0:|\mathcal{H}|-1\right\} $. It is straightforward
to observe that this STCD process jointly satisfies conditions (i)
and (ii) given in Subsection \ref{subsec:Relation-Between-the}, if
and only if its corresponding branch gains denoted by $\phi_{n}\left(k_{n-1},k_{n}\right)$
jointly satisfy the following conditions:

(iii) $\phi_{n}\left(k_{n-1},k_{n}\right)\neq0$ for all $n\in\left\{ 1:N\right\} $.

(iv) $\phi_{n}\left(k_{n-1},k_{n}\right)=D$ for at least one $n\in\left\{ 1:N\right\} $.

Let us define the path metric for the path representing this STCD
process as the product of its branch metrics; i.e., $\stackrel[n=0]{N}{\Pi}\phi_{n}\left(k_{n-1},k_{n}\right)$,
where the arithmetic operation on $D$ is defined such that: 
\begin{equation}
D.D=D\label{eq:D}
\end{equation}
Then, from conditions (iii) and (iv), and the discussions above, it
follows that an STCD process represents an element of $\mathcal{A}_{\delta}$
if and only if the path metric of its corresponding path on the JEC
trellis is equal to $D$.

Note that as soon as the first branch with a gain $\phi_{n}\left(k_{n-1},k_{n}\right)=D$
is observed, the condition $\boldsymbol{c}_{1}\neq\boldsymbol{c}_{2}$
is verified. Therefore, when we multiply the branch gains $\phi_{n}\left(k_{n-1},k_{n}\right)$,
we do not need to increment the exponent of the dummy variable $D$
beyond one. Hence, the arithmetic rule $D.D=D$ is employed to simplify
the calculations without affecting the results.

\subsection{Recursive Computation of $|\mathcal{A}_{\delta}|$}\label{subsec:Recursive-Computation-of}

From the discussions provided in the previous subsection, we conclude
that a length-$N$ path over the JEC trellis corresponds to a four-tuple
$\left(\boldsymbol{c}_{1},\boldsymbol{c}_{2},\boldsymbol{\lambda}_{1},\boldsymbol{\lambda}_{2}\right)\in\mathcal{A}_{\delta}$
if and only if its path metric is $D$ and it terminates at a JEC
state for which $\theta_{1}=\theta_{2}=\delta$. Therefore, if $\beta_{n,k}$,
$n\in\left\{ 1:N\right\} $, denotes the number of length-$n$ paths
with path metric $D$ and terminating at $\boldsymbol{H}_{k}$, we
have:

\begin{equation}
|\mathcal{A}_{\delta}|=\sum_{k\in\mathcal{K}_{\delta}}\beta_{N,k}\label{eq:A_delta_beta}
\end{equation}
where $\mathcal{K}_{\delta}$ denotes the set of indices $k$ corresponding
to all $\boldsymbol{H}_{k}$ such that $\theta_{1}=\theta_{2}=\delta$.

In order to find $\beta_{n,k}$, let us define $\alpha_{n,k}$ as
the number of length-$n$ paths with path metric $1$ and terminating
at $\boldsymbol{H}_{k}$. Define a polynomial:

\begin{equation}
\xi_{n,k}\left(D\right)=\alpha_{n,k}+\beta_{n,k}.D\label{eq:xi_def}
\end{equation}

From (\ref{eq:phi_kk_def}) and by recalling the definition of the
path metric and the arithmetic of $D.D=D$, it is straightforward
to observe that:

\begin{equation}
\xi_{n,k}\left(D\right)=\stackrel[k'=0]{|\mathcal{H}|-1}{\sum}\phi_{n}\left(k',k\right).\xi_{n-1,k'}\left(D\right)\label{eq:xi_k_sum-2}
\end{equation}
where we have extended the definition of $\phi_{n}\left(k',k\right)$
by letting $\phi_{n}\left(k',k\right)=0$ if there is no branch connecting
$\boldsymbol{H}_{k'}$ to $\boldsymbol{H}_{k}$ in the $n$-th time
step on the JEC trellis.

To verify (\ref{eq:xi_k_sum-2}), consider fixed states $\boldsymbol{H}_{k'}$
and $\boldsymbol{H}_{k}$. According to the above definitions, the
numbers of length-$(n-1)$ paths that terminate at $\boldsymbol{H}_{k'}$
with path metrics $1$ and $D$ are $\alpha_{n-1,k'}$ and $\beta_{n-1,k'}$,
respectively. If $\phi_{n}\left(k',k\right)=1$, these paths can be
extended to $\alpha_{n-1,k'}$ and $\beta_{n-1,k'}$ length-$n$ paths
terminating at $\boldsymbol{H}_{k}$ with path metrics $1$ and $D$,
respectively. On the other hand, if $\phi_{n}\left(k',k\right)=D$,
these paths are extended to $\alpha_{n-1,k'}+\beta_{n-1,k'}$ length-$n$
paths terminating at $\boldsymbol{H}_{k}$, all with path metric $D$.
This is consistent with (\ref{eq:xi_k_sum-2}), where the term $D\cdot\xi_{n-1,k'}\left(D\right)$
becomes $\left(\alpha_{n-1,k'}+\beta_{n-1,k'}\right)D$ by employing
the arithmetic rule $D\cdot D=D$ and by noting that $\xi_{n-1,k'}\left(D\right)$
has been defined as $\alpha_{n-1,k'}+\beta_{n-1,k'}D$.

If we define $\boldsymbol{\Phi}_{n}\left(D\right)$ as an $|\mathcal{H}|\times|\mathcal{H}|$
matrix with entries $\phi_{n}\left(k',k\right)$ and define a vector
of polynomials: 
\begin{equation}
\boldsymbol{\xi}_{n}\left(D\right)=\left(\xi_{n,0}\left(D\right),\ldots,\xi_{n,|\mathcal{H}|-1}\left(D\right)\right)\label{eq:xi_vec_def-1}
\end{equation}
we may write (\ref{eq:xi_k_sum-2}) in matrix form as: 
\begin{equation}
\boldsymbol{\xi}_{n}\left(D\right)=\boldsymbol{\xi}_{n-1}\left(D\right)\times\boldsymbol{\Phi}_{n}\left(D\right)\label{eq:xi_n_matrix-1}
\end{equation}
where $\times$ denotes matrix multiplication. Now, assuming all paths
start from $\boldsymbol{H}_{0}$, we may employ the initial vector:
\begin{equation}
\boldsymbol{\xi}_{0}\left(D\right)=\left(1,0,\ldots,0\right)\label{eq:xi0_init}
\end{equation}
and find $\boldsymbol{\xi}_{N}\left(D\right)$ using the recursive
equation (\ref{eq:xi_n_matrix-1}).

It is worth noting that although the size of the JCD set is determined
by the $\beta_{N,k}$ values, computing $\beta_{n,k}$ requires both
the $\beta_{n-1,k'}$ and $\alpha_{n-1,k'}$ values for $k'\in\{0:|\mathcal{H}|-1\}$,
according to (\ref{eq:xi_def}) and (\ref{eq:xi_k_sum-2}). Furthermore,
the $\alpha_{n,k}$ values will be employed in Lemma \ref{lem:average-embedding-num}
to derive a bound on the average embedding number, $\bar{g}$.

Note that in order to employ the recursive solution given in (\ref{eq:xi_n_matrix-1}),
we must determine the $\phi_{n}\left(k',k\right)$ values. These values
can be determined using the lemmas presented in the next subsection.

\subsection{Finding the Branch Gains}\label{subsec:Findin-Branch-gains}

In this section we show how to find the branch gains $\phi_{n}\left(k',k\right)$.
For this, we use the following lemmas. 
\begin{lem}
\label{lem:phi-1}\foreignlanguage{american}{Define $\mathcal{U}\left(m'_{1},m'_{2},\theta'_{1},\theta'_{2}\right)$
as the set of all 4-tuples $\left(m_{1},m_{2},\theta_{1},\theta_{2}\right)$
such that $\theta_{t}\in\left\{ \theta'_{t},\theta'_{t}+1\right\} $
and an immediate transition from state $S_{m'_{t}}$ to state $S_{m_{t}}$
is allowed by the finite-state encoder of code $\mathcal{C}$, for
$t=1,2$. If an STCD process visits a JEC state $\boldsymbol{H}_{k'}=\left(m'_{1},m'_{2},\theta'_{1},\theta'_{2},\boldsymbol{q}'\right)$
at stage $n-1$, it will visit one of the states $\boldsymbol{H}_{k}=\left(m_{1},m_{2},\theta_{1},\theta_{2},\boldsymbol{q}\right)$
at stage $n$, where $\left(m_{1},m_{2},\theta_{1},\theta_{2}\right)\in\mathcal{U}\left(m'_{1},m'_{2},\theta'_{1},\theta'_{2}\right)$,
and $\boldsymbol{q}$ is determined according to Table \ref{tab:q-vals}.
The parameters and notation used in Table \ref{tab:q-vals} are defined
in Definition \ref{def:lem-phi1-notation} below}. 
\end{lem}
\begin{IEEEproof}
The proof is given in the appendix. 
\end{IEEEproof}
\begin{defn}
\label{def:lem-phi1-notation}Here we define the notation used in
Table \foreignlanguage{american}{\ref{tab:q-vals}. For JEC states
$\boldsymbol{H}_{k'}=\left(m'_{1},m'_{2},\theta'_{1},\theta'_{2},\boldsymbol{q}'\right)$
and $\boldsymbol{H}_{k}=\left(m_{1},m_{2},\theta_{1},\theta_{2},\boldsymbol{q}\right)$,
parameters $\sigma_{1}=\theta_{1}-\theta'_{1}$ and $\sigma_{2}=\theta_{2}-\theta'_{2}$
denote the number of deletions imposed by Ch-1 and Ch-2 when an STCD
process transitions from $\boldsymbol{H}_{k'}$ to $\boldsymbol{H}_{k}$.
Also, $\sigma_{3}\in\left\{ 0,1,2\right\} $ denotes
the channel with the longer output sequence at stage $n-1$. Since
the lengths of channel output sequences at stage $n-1$ are $n-1-\theta'_{1}$
and $n-1-\theta'_{2}$, we define $\sigma_{3}$ such that $\sigma_{3}=1$
if $\theta'_{1}<\theta'_{2}$, $\sigma_{3}=2$ if $\theta'_{2}<\theta'_{1}$,
and $\sigma_{3}=0$ if $\theta'_{1}=\theta'_{2}$. Also, $\sigma_{0}=|\theta_{1}-\theta_{2}|$
denotes the effective length of vector $\boldsymbol{q}$; i.e., the
maximum number of entries in $\boldsymbol{q}$ that may have a non-zero
value. Vector $\overleftarrow{\boldsymbol{q}'}$ is defined as a shifted
version of $\boldsymbol{q}'$ such that the $i$-th element of $\overleftarrow{\boldsymbol{q}'}$
is equal to the $\left(i+1\right)$-th element of $\boldsymbol{q}'$
for $i\in\left\{ 1:\delta-1\right\} $, and the $\delta$-th element
of $\overleftarrow{\boldsymbol{q}'}$ is zero. For example, if $\boldsymbol{q}'=\left(2,1,2,3,0\right)$
then $\overleftarrow{\boldsymbol{q}'}=\left(1,2,3,0,0\right)$. Finally,
the function $f\left(\boldsymbol{q}',\sigma_{0},a_{1}\right)$ returns
a length-$\delta$ vector whose $\sigma_{0}$-th element is equal
to $a_{1}$ and in any other positions it has an element that is identical
to the element of $\boldsymbol{q}'$ at that position. For example,
if $\boldsymbol{q}'=\left(2,1,0,0,0\right)$, then $f\left(\boldsymbol{q}',3,2\right)=\text{\ensuremath{\left(2,1,2,0,0\right)}}$.
Also, }$a_{t}$, $t=1,2$, denotes the symbol generated by the finite
state encoder of code $\mathcal{C}$, when the encoder transitions
from state $S_{m'_{t}}$ to state $S_{m_{t}}$.\foreignlanguage{american}{
Note that $a_{1},a_{2}$ in Table \ref{tab:q-vals} are identical
to $a_{1}\left(k',k\right)$ and $a_{2}\left(k',k\right)$ employed
in (\ref{eq:phi_kk_def}); however, their dependence on $k',k$ is
dropped for clarity of notation. } 
\end{defn}
\begin{table}
\caption{The values of $\boldsymbol{q}$ corresponding to Lemma \ref{lem:phi-1}.
The parameters used in this table are defined in Definition \ref{def:lem-phi1-notation}.}\label{tab:q-vals}

\selectlanguage{american}%
\centering%
\begin{tabular}{|c|c|}
\hline 
$\left(\sigma_{1},\sigma_{2},\sigma_{3}\right)$  & $\boldsymbol{q}$\tabularnewline
\hline 
\hline 
$\left(1,1,0\right)$  & $\boldsymbol{q}'$\tabularnewline
\hline 
$\left(1,1,1\right)$  & $\boldsymbol{q}'$\tabularnewline
\hline 
$\left(1,1,2\right)$  & $\boldsymbol{q}'$\tabularnewline
\hline 
$\left(0,0,0\right)$  & $\boldsymbol{q}'$\tabularnewline
\hline 
$\left(0,0,1\right)$  & $f\left(\overleftarrow{\boldsymbol{q}'},\sigma_{0},a_{1}\right)$\tabularnewline
\hline 
$\left(0,0,2\right)$  & $f\left(\overleftarrow{\boldsymbol{q}'},\sigma_{0},a_{2}\right)$\tabularnewline
\hline 
$\left(0,1,0\right)$  & $f\left(\boldsymbol{q}',\sigma_{0},a_{1}\right)$\tabularnewline
\hline 
$\left(0,1,1\right)$  & $f\left(\boldsymbol{q}',\sigma_{0},a_{1}\right)$\tabularnewline
\hline 
$\left(0,1,2\right)$  & $\overleftarrow{\boldsymbol{q}'}$\tabularnewline
\hline 
$\left(1,0,0\right)$  & $f\left(\boldsymbol{q}',\sigma_{0},a_{2}\right)$\tabularnewline
\hline 
$\left(1,0,1\right)$  & $\overleftarrow{\boldsymbol{q}'}$\tabularnewline
\hline 
$\left(1,0,2\right)$  & $f\left(\boldsymbol{q}',\sigma_{0},a_{2}\right)$\tabularnewline
\hline 
\end{tabular}\selectlanguage{english}%
\end{table}

\selectlanguage{american}%
\begin{lem}
\label{lem:phi-2}If an STCD process transitions from a JEC state
$\boldsymbol{H}_{k'}=\left(m'_{1},m'_{2},\theta'_{1},\theta'_{2},\boldsymbol{q}'\right)$
at stage $n-1$ to a JEC state $\boldsymbol{H}_{k}=\left(m_{1},m{}_{2},\theta{}_{1},\theta{}_{2},\boldsymbol{q}\right)$
at stage $n$, the increment in the prefix-Hamming distance between
its two channel outputs due to this transition, denoted by $\Delta_{n}\left(k',k\right)$,
is equal to $1$ if and only if one of the following conditions is
satisfied:\foreignlanguage{english}{ 
\begin{equation}
\begin{array}{l}
\sigma_{3}=\sigma_{2}=\sigma_{1}=0,a_{1}\left(k',k\right)\neq a_{2}\left(k',k\right)\\
\sigma_{3}=1,\sigma_{2}=0,a_{2}\left(k',k\right)\neq q'{}^{\left(1\right)}\\
\sigma_{3}=2,\sigma_{1}=0,a_{1}\left(k',k\right)\neq q'{}^{\left(1\right)}
\end{array}\label{eq:Lem-phi2-conditions}
\end{equation}
In all other cases, $\Delta_{n}\left(k',k\right)=0$. The parameters
$\sigma_{1},\sigma_{2},\sigma_{3}$ are defined in Definition \ref{def:lem-phi1-notation}
and $a_{t}\left(k',k\right)$, $t=1,2$, denotes the symbol generated
by the finite-state encoder of code $\mathcal{C}$ when it transitions
from state $S_{m'_{t}}$ to state $S_{m_{t}}$. } 
\end{lem}
\selectlanguage{english}%

\begin{IEEEproof}
The proof is given in the appendix. 
\end{IEEEproof}
\selectlanguage{american}%
We may employ Lemmas \ref{lem:phi-1} and \ref{lem:phi-2} to determine
the values of $\phi_{n}\left(k',k\right)$ as follows. First, for
each fixed JEC state $\boldsymbol{H}_{k'}=\left(m'_{1},m'_{2},\theta'_{1},\theta'_{2},\boldsymbol{q}'\right)$,
we employ Lemma \ref{lem:phi-1} to determine all JEC states $\boldsymbol{H}_{k}$
for which there exists a branch from $\boldsymbol{H}_{k'}$ to $\boldsymbol{H}_{k}$
in the JEC trellis. To this end, we first determine all 4-tuples $\left(m_{1},m_{2},\theta_{1},\theta_{2}\right)$
in the set $\mathcal{U}\left(m'_{1},m'_{2},\theta'_{1},\theta'_{2}\right)$.
Then, for each such $\left(m_{1},m_{2},\theta_{1},\theta_{2}\right)$,
we determine the corresponding value of $\boldsymbol{q}$ from Table
\ref{tab:q-vals}. For each resulting $\boldsymbol{H}_{k}=\left(m_{1},m_{2},\theta_{1},\theta_{2},\boldsymbol{q}\right)$,
we determine the corresponding value of $\Delta_{n}\left(k',k\right)$
using Lemma \ref{lem:phi-2}. Finally, we obtain the corresponding
value of $\phi_{n}\left(k',k\right)$ from (\ref{eq:phi_kk_def}).

\selectlanguage{english}%
After finding matrices $\boldsymbol{\Phi}_{n}\left(D\right)=\left[\phi_{n}\left(k',k\right)\right]$,
we may find the values of $\beta_{n,k}$ by employing the following
approach. Let us decompose matrix $\boldsymbol{\Phi}_{n}\left(D\right)$
as: 
\begin{equation}
\boldsymbol{\Phi}_{n}\left(D\right)=\boldsymbol{\Phi}_{n}\left(0\right)+D.\boldsymbol{\Phi}_{n}^{'}\left(0\right)\label{eq:phi_n_decompose}
\end{equation}
where $\boldsymbol{\Phi}_{n}\left(0\right)$ is a binary matrix obtained
by setting $D=0$ in $\boldsymbol{\Phi}_{n}\left(D\right)$; i.e.,
its entry at the $k'$-th row and $k$-th column is one if and only
if $\phi_{n}\left(k',k\right)=1$ and is zero otherwise. Also, $\boldsymbol{\Phi}_{n}^{'}\left(0\right)$
is a binary matrix whose entry at the $k'$-th row and $k$-th column
is one if and only if $\phi_{n}\left(k',k\right)=D$ and is zero otherwise.

It is clear that: 
\begin{equation}
\boldsymbol{\Phi}_{n}\left(0\right)+\boldsymbol{\Phi}_{n}^{'}\left(0\right)=\boldsymbol{\Phi}_{n}\left(1\right)\label{eq:phi_n_1}
\end{equation}
where $\boldsymbol{\Phi}_{n}\left(1\right)$ is a binary matrix obtained
by setting $D=1$ in $\boldsymbol{\Phi}_{n}\left(D\right)$.

Let us define the vectors: 
\begin{equation}
\begin{array}{c}
\boldsymbol{\alpha}_{n}=\left(\alpha_{n,0},\ldots,\alpha_{n,|\mathcal{H}|-1}\right)\\
\boldsymbol{\beta}_{n}=\left(\beta_{n,0},\ldots,\beta_{n,|\mathcal{H}|-1}\right)
\end{array}\label{eq:alpha_n_def}
\end{equation}
It is clear that $\boldsymbol{\xi}_{n-1}\left(D\right)=\boldsymbol{\alpha}_{n-1}+D.\boldsymbol{\beta}_{n-1}$.
Therefore, using (\ref{eq:xi_def}), (\ref{eq:xi_n_matrix-1}), (\ref{eq:phi_n_1})
and by recalling the arithmetic of $D.D$ we obtain the following
recursive equations: 
\begin{equation}
\begin{array}{l}
\boldsymbol{\beta}_{n}=\boldsymbol{\alpha}_{n-1}\times\boldsymbol{\Phi}_{n}^{'}\left(0\right)+\boldsymbol{\beta}_{n-1}\times\boldsymbol{\Phi}_{n}\left(1\right)\\
\boldsymbol{\alpha}_{n}=\boldsymbol{\alpha}_{n-1}\times\boldsymbol{\Phi}_{n}\left(0\right)
\end{array}\label{eq:beta_n_recursive}
\end{equation}
where $\times$ denotes matrix multiplication. These recursive equations
can be solved using the initial conditions $\boldsymbol{\alpha}_{0}=\left(1,0,\ldots,0\right)$
and $\boldsymbol{\beta}_{0}=\left(0,0,\ldots,0\right)$. These initial
conditions are equivalent to the single initial condition $\boldsymbol{\xi}_{0}\left(D\right)=\left(1,0,\ldots,0\right)$.

Once the vector $\boldsymbol{\beta}_{N}$ is found, we may compute
$|\mathcal{A}_{\delta}|$ using (\ref{eq:A_delta_beta}). Also, we
may plug (\ref{eq:A_delta_beta}) into (\ref{eq:Pe_A_ub_fixed_del})
to obtain the upper bound on the frame error probability of the finite-state
code as: 
\begin{equation}
\textup{Pr}\left(\mathcal{E}\right)\leq\frac{\sum_{k\in\mathcal{K}_{\delta}}\beta_{N,k}}{2{N \choose \delta}|\mathcal{C}|}.\label{eq:Pe_ub_conv_mar}
\end{equation}

In the following, we provide examples to illustrate how the quantities
$\phi_{n}\left(k',k\right)$ are computed and how the recursive equations
in (\ref{eq:beta_n_recursive}) operate. 
\begin{example}
\label{exa:toy-example}Let $\mathcal{C}$ be a 2-state convolutional
code with generator matrix $G\left(X\right)=\left[1,1+X\right]$ and
states $S_{0}=0$ and $S_{1}=1$. We map the four possible outputs
of the encoder, namely $00$, $01$, $10$, and $11$, to the 4-ary
symbols $0$, $1$, $2$, and $3$, respectively. Therefore, it is
straightforward to observe that when the encoder transitions from
$S_{0}$ to $S_{0}$, from $S_{0}$ to $S_{1}$, from $S_{1}$ to
$S_{0}$, and from $S_{1}$ to $S_{1}$, the corresponding output
symbols are $0$, $3$, $1$, and $2$, respectively. Also, we assume
$\delta=1$; therefore, the vector $\boldsymbol{q}$ has length one
and can be represented by a scalar in this case. 
\end{example}
Now, let us consider transitions from state $\boldsymbol{H}_{0}=\left(0,0,0,0,0\right)$
on the JEC trellis. It is clear that the set $\mathcal{U}\left(0,0,0,0\right)$
has 16 elements. From Lemma \ref{lem:phi-1}, we know that for each
$\left(m_{1},m_{2},\theta_{1},\theta_{2}\right)\in\mathcal{U}\left(0,0,0,0\right)$,
there exists a $q$, determined according to Table \ref{tab:q-vals},
such that an STCD process may transition from $\boldsymbol{H}_{0}$
to the JEC state $\boldsymbol{H}_{k}=\left(m_{1},m_{2},\theta_{1},\theta_{2},q\right)$.
Here, we consider three representative elements of $\mathcal{U}\left(0,0,0,0\right)$,
namely $\left(1,0,0,0\right)$, $\left(1,1,0,1\right)$, and $\left(0,1,1,0\right)$.

Let us first examine the case where $\left(m_{1},m_{2},\theta_{1},\theta_{2}\right)=\left(1,0,0,0\right)$.
In this case, by using Definition \ref{def:lem-phi1-notation} we
find $a_{1}=3$, $a_{2}=0$, $\sigma_{0}=0$, $\sigma_{1}=0$, $\sigma_{2}=0$,
and $\sigma_{3}=0$. Hence, using Table \ref{tab:q-vals}, we find
$q=q'$, where $q'$ is equal to the fifth entry of the origin state,
$\boldsymbol{H}_{0}$; i.e., $q'=0$. In conclusion, when the origin
state is $\boldsymbol{H}_{0}$ and the first four elements of the
destination state are $\left(m_{1},m_{2},\theta_{1},\theta_{2}\right)=\left(1,0,0,0\right)$,
the fifth element is $q=0$. Therefore, an STCD process may transition
from $\boldsymbol{H}_{0}$ to the JEC state $\left(1,0,0,0,0\right)$.

Let us employ a labeling for JEC states $\boldsymbol{H}_{k}=\left(m_{1},m_{2},\theta_{1},\theta_{2},q\right)$
such that if $\theta_{1}=\theta_{2}=0$, then $k=2m_{1}+m_{2}$; if
$\theta_{1}=\theta_{2}=1$, then $k=4+2m_{1}+m_{2}$; if $\theta_{1}=0$
and $\theta_{2}=1$, then $k=8+q+4\left(2m_{1}+m_{2}\right)$; and
if $\theta_{1}=1$ and $\theta_{2}=0$, then $k=24+q+4\left(2m_{1}+m_{2}\right)$.
With this labeling, the state $\left(1,0,0,0,0\right)$ is labeled
as $\boldsymbol{H}_{2}$. Now, using Lemma \ref{lem:phi-2} and noting
that $\sigma_{1}=\sigma_{2}=\sigma_{3}=0$ and $a_{1}\neq a_{2}$,
we obtain $\Delta_{n}\left(0,2\right)=1$. Finally, from (\ref{eq:phi_kk_def})
we find the branch gain $\phi_{n}\left(0,2\right)=0$.

When $\left(m_{1},m_{2},\theta_{1},\theta_{2}\right)=\left(1,1,0,1\right)$,
from Definition \ref{def:lem-phi1-notation} we have $a_{1}=3$, $a_{2}=3$,
$\sigma_{1}=0$, $\sigma_{2}=1$, $\sigma_{3}=0$, and $\sigma_{0}=1$.
Therefore, from Table \ref{tab:q-vals}, we find $q=f\left(q',\sigma_{0},a_{1}\right)=3$;
i.e., an STCD process may transition from $\boldsymbol{H}_{0}$ to
$\boldsymbol{H}_{23}=\left(1,1,0,1,3\right)$, where the index $k=23$
is found using the labeling described above. Now, using Lemma \ref{lem:phi-2},
we find $\Delta_{n}\left(0,23\right)=0$, and using (\ref{eq:phi_kk_def}),
we find $\phi_{n}\left(0,23\right)=1$.

\begin{figure}
\centering\includegraphics[scale=0.2]{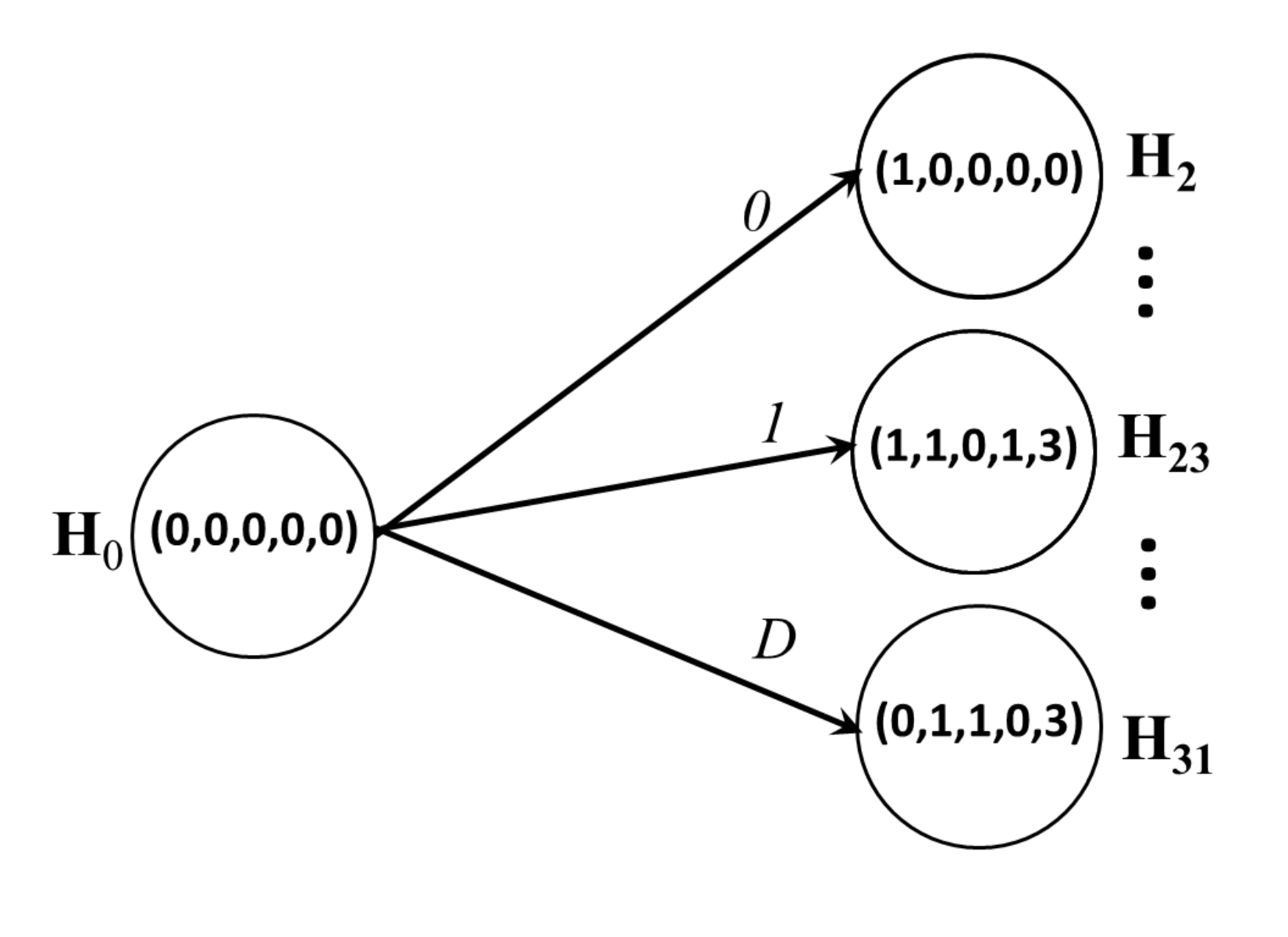}

\caption{Transitions from state $\boldsymbol{H}_{0}$ to three representative
states on the JEC trellis for the scenario considered in Example \ref{exa:toy-example}.
The corresponding branch gains $\phi_{n}\left(k',k\right)$ are indicated
on each branch.}\label{fig:Transitions-from-state}
\end{figure}

Using a similar approach, we may show that the value of $q$ corresponding
to $\left(m_{1},m_{2},\theta_{1},\theta_{2}\right)=\left(0,1,1,0\right)$
is $3$; therefore, an STCD process may transition from $\boldsymbol{H}_{0}$
to $\boldsymbol{H}_{31}=\left(0,1,1,0,3\right)$. For such a transition,
we have $a_{1}=0$, $a_{2}=3$, $\sigma_{1}=1$, $\sigma_{2}=0$,
and $\sigma_{3}=0$. Therefore, using Lemma \ref{lem:phi-2}, we find
$\Delta_{n}\left(0,31\right)=0$, and then using (\ref{eq:phi_kk_def}),
we find $\phi_{n}\left(0,31\right)=D$. These transitions, along with
their corresponding branch gains, are illustrated in Fig. \ref{fig:Transitions-from-state}. 
\begin{example}
\label{exa:full-trellis-example}In this example, our goal is to explicitly
track the evolution of the $\alpha_{n,k}$ and $\beta_{n,k}$ values
through the JEC trellis diagram and show how these quantities contribute
to the final computation of the JCD set size. However, we note that
even for the simplest case in which the finite-state code has two
states and $\delta=1$, the total number of JEC states is $40$, which
is too large for illustrative purposes. Therefore, we consider a toy
example in which we assume that there exists a JEC trellis with four
JEC states, $\boldsymbol{H}_{0},\ldots,\boldsymbol{H}_{3}$, and the
gain matrix: 
\begin{equation}
\boldsymbol{\Phi}_{n}\left(D\right)=\left[\begin{array}{cccc}
1 & 1 & 0 & 0\\
0 & 0 & 1 & D\\
D & 0 & 1 & 0\\
0 & D & 0 & 1
\end{array}\right].\label{eq:Phi_n_mat_toy}
\end{equation}
Also, we assume $\mathcal{K}_{\delta}=\left\{ 1,3\right\} $, where
$\mathcal{K}_{\delta}$ denotes the set of indices $k$ corresponding
to all $\boldsymbol{H}_{k}$ such that $\theta_{1}=\theta_{2}=\delta$.
Although such a JEC trellis diagram does not exist in practice, we
employ it as a tool to illustrate how the $\alpha_{n,k}$ and $\beta_{n,k}$
values are recursively updated.

To apply the recursive equations given in (\ref{eq:beta_n_recursive}),
we first obtain the binary matrices $\boldsymbol{\Phi}_{n}\left(0\right)$
and $\boldsymbol{\Phi}_{n}\left(1\right)$ by setting $D=0$ and $D=1$
in $\boldsymbol{\Phi}_{n}\left(D\right)$, as follows: 
\begin{equation}
\boldsymbol{\Phi}_{n}\left(0\right)=\left[\begin{array}{cccc}
1 & 1 & 0 & 0\\
0 & 0 & 1 & 0\\
0 & 0 & 1 & 0\\
0 & 0 & 0 & 1
\end{array}\right]\label{eq:example_phi0}
\end{equation}

\begin{equation}
\boldsymbol{\Phi}_{n}\left(1\right)=\left[\begin{array}{cccc}
1 & 1 & 0 & 0\\
0 & 0 & 1 & 1\\
1 & 0 & 1 & 0\\
0 & 1 & 0 & 1
\end{array}\right]\label{eq:example_phi1}
\end{equation}

Also, we find the matrix $\boldsymbol{\Phi}'_{n}\left(0\right)$ using
(\ref{eq:phi_n_1}) as follows: 
\begin{equation}
\boldsymbol{\Phi'}_{n}\left(0\right)=\left[\begin{array}{cccc}
0 & 0 & 0 & 0\\
0 & 0 & 0 & 1\\
1 & 0 & 0 & 0\\
0 & 1 & 0 & 0
\end{array}\right]\label{eq:example_phiprim0}
\end{equation}

Now, using the initial vectors $\boldsymbol{\alpha}_{0}=\left[1,0,0,0\right]$
and $\boldsymbol{\beta}_{0}=\left[0,0,0,0\right]$, we apply the recursive
equations derived in (\ref{eq:beta_n_recursive}) and obtain: 
\begin{equation}
\begin{array}{c}
\boldsymbol{\beta}_{1}=\left[0,0,0,0\right]\\
\boldsymbol{\alpha}_{1}=\left[1,1,0,0\right]\\
\boldsymbol{\beta}_{2}=\left[0,0,0,1\right]\\
\boldsymbol{\alpha}_{2}=\left[1,1,1,0\right]\\
\boldsymbol{\beta}_{3}=\left[1,1,0,2\right]\\
\boldsymbol{\alpha}_{3}=\left[1,1,2,0\right]\\
\boldsymbol{\beta}_{4}=\left[3,3,1,4\right]
\end{array}\label{eq:example_beta_alpha_recur}
\end{equation}

Therefore, assuming $N=4$, using (\ref{eq:A_delta_beta}) and noting
that $\mathcal{K}_{\delta}=\left\{ 1,3\right\} $ and $\boldsymbol{\beta}_{4}=\left[\beta_{4,0},\ldots,\beta_{4,3}\right]$,
we obtain: 
\[
|\mathcal{A}_{\delta}|=\beta_{4,1}+\beta_{4,3}=7.
\]

Note that the same procedure given in this toy example may be applied
to cases where the JEC trellis corresponds to an actual finite-state
code $\mathcal{C}$. For instance, when $\delta=1$ and $\mathcal{C}$
is a convolutional code with generator matrix $G\left(X\right)=[1,1+X]$,
the branch gains $\phi_{n}\left(k',k\right)$ for all $k',k\in\left\{ 0:|\mathcal{H}|-1\right\} $
can be obtained by following the same steps as those explained in
Example \ref{exa:toy-example}. Then, the $|\mathcal{H}|$ by $|\mathcal{H}|$
matrix $\boldsymbol{\Phi}_{n}\left(D\right)=\left[\phi_{n}\left(k',k\right)\right]$
can be decomposed into the binary matrices $\boldsymbol{\Phi}_{n}\left(0\right)$,
$\boldsymbol{\Phi}_{n}\left(1\right)$, $\boldsymbol{\Phi}'_{n}\left(0\right)$,
as shown above. These binary matrices are then employed to run the
recursive equations given in (\ref{eq:beta_n_recursive}) and find
the vector $\boldsymbol{\beta}_{N}$. However, even for the simple
code of Example \ref{exa:toy-example}, the total number of JEC states
is $|\mathcal{H}|=40$. Therefore, the vectors $\boldsymbol{\alpha}_{n}$
and $\boldsymbol{\beta}_{n}$ have $40$ elements and the matrix $\boldsymbol{\Phi}_{n}\left(D\right)$
has $40\times40$ elements in that case. 
\end{example}

\subsection{Computational Complexity}\label{subsec:Computational-complexity}

In this section we study the complexity of the proposed method. Let
us begin by noting that although the dimension of matrix $\boldsymbol{\Phi}_{n}\left(D\right)$
increases by increasing the number of JEC states, $|\mathcal{H}|$,
this matrix may be sparse, depending on the structure of the finite-state
code $\mathcal{C}$. Specifically, for a fixed $\boldsymbol{H}_{k'}=\left(m'_{1},m'_{2},\theta'_{1},\theta'_{2},\boldsymbol{q}'\right)$,
the $k'$-th row of $\boldsymbol{\Phi}_{n}\left(D\right)$ includes
a maximum number of $|\mathcal{U}\left(m'_{1},m'_{2},\theta'_{1},\theta'_{2}\right)|$
non-zero entries. This follows from the fact that according to Lemma
\ref{lem:phi-1}, the total number of branches leaving $\boldsymbol{H}_{k'}$
is $|\mathcal{U}\left(m'_{1},m'_{2},\theta'_{1},\theta'_{2}\right)|$
(out of which, some branches may have a branch gain zero). Also, recall
that $\mathcal{U}\left(m'_{1},m'_{2},\theta'_{1},\theta'_{2}\right)$
is defined as the set of all 4-tuples $\left(m_{1},m_{2},\theta_{1},\theta_{2}\right)$
for which $\theta_{t}\in\left\{ \theta'_{t},\theta'_{t}+1\right\} $
and the finite-state encoder allows an immediate transition from $S_{m'_{t}}$
to $S_{m_{t}}$ for $t=1,2$. Therefore, the size of this set can
be bounded as follows: 
\begin{equation}
|\mathcal{U}\left(m'_{1},m'_{2},\theta'_{1},\theta'_{2}\right)|\leq4\mu_{\textup{max}}^{2}\label{eq:U-set-size}
\end{equation}
where $\mu_{\textup{max}}$ denotes the maximum number of branches
leaving any state $S_{m}$ in the state diagram of code $\mathcal{C}$.
Also, by noting that the first $|\theta_{1}-\theta_{2}|$ elements
of vector $\boldsymbol{q}$ in Definition \ref{def:JEC} may take
one of the four values of $0,1,2$ 0r $3$, it is straightforward
to show that: 
\begin{equation}
|\mathcal{H}|=M^{2}\times\stackrel[\theta_{1}=0]{\delta}{\sum}\stackrel[\theta_{2}=0]{\delta}{\sum}4^{|\theta_{1}-\theta_{2}|}.\label{eq:num_of_JEC_states}
\end{equation}

If we consider a class of codes for which $\mu_{\textup{max}}$ is
a constant that does not depend on the number of states, $M$, the
number of non-zero elements at each row of $\boldsymbol{\Phi}_{n}\left(D\right)$
is always bounded by a constant, $4\mu_{\textup{max}}^{2}$, regardless
of the number of JEC states, $|\mathcal{H}|$. For example, let us
consider the class of rate $\frac{1}{2}$ convolutional codes with
one input bit stream and two output bit streams, where the two output
bit streams are merged to form 4-ary symbols. In such a case, although
the number of states grows exponentially with the memory size of the
code, the number of branches leaving each state is always $\mu_{\textup{max}}=2$.
Therefore, each row of $\boldsymbol{\Phi}_{n}\left(D\right)$ has
a maximum of $16$ non-zero entries, regardless of the value of $|\mathcal{H}|$.
This also applies to a more general class of finite-state codes considered
in Section \ref{sec:Code-Design}.

The sparsity of $\boldsymbol{\Phi}_{n}\left(D\right)$ carries over
to the matrices $\boldsymbol{\Phi}_{n}^{'}\left(0\right)$, $\boldsymbol{\Phi}_{n}\left(1\right)$,
and $\boldsymbol{\Phi}_{n}\left(0\right)$, which significantly reduces
the computational complexity of calculating $\boldsymbol{\beta}_{n}$
using (\ref{eq:beta_n_recursive}). Furthermore, since $\boldsymbol{\Phi}_{n}^{'}\left(0\right)$,
$\boldsymbol{\Phi}_{n}\left(1\right)$, and $\boldsymbol{\Phi}_{n}\left(0\right)$
are binary matrices, the calculation of $\boldsymbol{\beta}_{n}$
involves only integer addition; no integer multiplication is required.

Also, a more natural way to evaluate the overall complexity is to
interpret the proposed recursion as a forward dynamic-programming
algorithm on the layered JEC trellis. The trellis contains $N+1$
stages, each with $|\mathcal{H}|$ JEC states. Each JEC state has
at most $4\mu_{\textup{max}}^{2}$ outgoing branches (as shown above).
Therefore, if $\mu_{\textup{max}}$ is a constant that does not depend
on $M$, the amount of work required at each stage is proportional
to $|\mathcal{H}|$. Consequently, the JCD set size can be computed
with an overall complexity of $O\left(N|\mathcal{H}|\right)$. By
using (\ref{eq:num_of_JEC_states}), it is clear that when $\delta$
is fixed, the computational complexity increases linearly with the
blocklength $N$ and quadratically with the number of states $M$.
This complexity characterization is consistent with the standard analysis
of trellis-based algorithms (see, e.g., \cite{Vardy1998}).

\subsection{Concatenation with Marker Codes}\label{subsec:Marker}

When we concatenate a marker code with the finite-state code, marker
symbols, known symbols placed at predetermined positions, are inserted
into the codeword. For example, consider a marker code that inserts
a marker symbol with value $2$ after every three symbols of the codeword
generated by the finite-state code. If for example the finite-state
encoder generates a codeword $\left(1,3,0,3,1,3\right)$, then the
concatenated code produces the codeword $\left(1,3,0,2,3,1,3,2\right)$.
This codeword has a length of $N=8$ and is transmitted in eight transmission
steps, with the fourth and the eighth transmission steps corresponding
to the marker symbols.

When the $n$-th transmission step corresponds to a marker symbol,
the branch gains may still be determined using Lemmas \ref{lem:phi-1}
and \ref{lem:phi-2}; however, in this case the set $\mathcal{U}\left(m'_{1},m'_{2},\theta'_{1},\theta'_{2}\right)$
is defined as the set of all 4-tuples $\left(m_{1},m_{2},\theta_{1},\theta_{2}\right)$
for which $m_{1}=m'_{1}$, $m_{2}=m'_{2}$, $\theta_{1}\in\left\{ \theta'_{1},\theta'_{1}+1\right\} $,
and $\theta_{2}\in\left\{ \theta'_{2},\theta'_{2}+1\right\} $. Also,
$a_{1}$ and $a_{2}$ are replaced by the marker symbol. This follows
from the fact that since this transmission step is dedicated to transmitting
the marker symbol, the finite-state encoders Enc-1 and Enc-2 do not
change their states during this step. Also, since the transmitted
symbol over both channels is the marker symbol, $a_{1},a_{2}$ in
Table \ref{tab:q-vals} and Lemma \ref{lem:phi-2} are identical to
the marker symbol. For example, for the above-mentioned concatenated
code with length $N=8$ where a marker symbol $2$ is inserted at
positions $n=4,8$, the values of $a_{1},a_{2}$ are set to $2$ for
transmission steps numbered $4$ and $8$.

\subsection{Approximation of $Pr\left(\mathcal{E}\right)$}\label{subsec:Approximation-of}

As discussed in Section \ref{sec:Performance-general}, in addition
to upper-bounding $Pr\left(\mathcal{E}\right)$ by $\frac{|\mathcal{A}_{\delta}|}{2{N \choose \delta}|\mathcal{C}|}$,
we may also approximate it as $\frac{|\mathcal{A}_{\delta}|}{2\overline{g}{N \choose \delta}|\mathcal{C}|}$,
where $\overline{g}$ denotes the average embedding number of the
graph $\mathcal{G}_{\delta}\left(\mathcal{C}\right)$ (see (\ref{eq:Pe_approx})).
However, evaluating this approximation requires the exact or an estimated
value of $\overline{g}$. In the following, we derive an upper bound
on $\overline{g}$ and use it as an approximation for evaluating (\ref{eq:Pe_approx}). 
\begin{lem}
\label{lem:average-embedding-num}The average embedding number $\overline{g}$
is upper-bounded as: 
\begin{equation}
\overline{g}\leq\frac{\sum_{k\in\mathcal{K}_{\delta}}\alpha_{N,k}}{{N \choose \delta}|\mathcal{C}|}\label{eq:gbar_upper_bound}
\end{equation}
where $\mathcal{K}_{\delta}$ denotes the set of indices $k$ corresponding
to all $\boldsymbol{H}_{k}$ such that $\theta_{1}=\theta_{2}=\delta$. 
\end{lem}
\begin{IEEEproof}
The proof is given in the appendix. 
\end{IEEEproof}
If we use the bound in (\ref{eq:gbar_upper_bound}) as an estimate
for $\overline{g}$ and substitute it along with (\ref{eq:A_delta_beta})
into (\ref{eq:Pe_approx}), we obtain the following approximation
on the FER:

\begin{equation}
Pr\left(\mathcal{E}\right)\approx\frac{\sum_{k\in\mathcal{K}_{\delta}}\beta_{N,k}}{2\times\sum_{k\in\mathcal{K}_{\delta}}\alpha_{N,k}}.\label{eq:Pe_ap_bet_alpha}
\end{equation}

As we will see in the next section, this approximation yields values
that are closer to the simulated results compared to those obtained
from the upper bound.

\section{Code Design}\label{sec:Code-Design}

In this section we employ the FER approximation given in (\ref{eq:Pe_ap_bet_alpha})
to design finite-state codes that outperform convolutional codes in
terms of the achieved FER values. For this, we use (\ref{eq:Pe_ap_bet_alpha})
as a cost function to search for the \textit{optimal} finite-state
(FS) code, defined as the code that minimizes the right hand side
of (\ref{eq:Pe_ap_bet_alpha}). Specifically, we evaluate (\ref{eq:Pe_ap_bet_alpha})
for the set of $M$-state FS codes that have exactly two outgoing
transitions from each state, and identify the code that minimizes
this value (assuming the marker pattern is fixed).

Unlike the class of $M$-state convolutional codes, for which the
number of codes is limited, the class of $M$-state FS codes may become
extremely large if one does not impose further conditions. Specifically,
since there exist $2M$ transitions in the state diagram, and each
transition may take one of the $M$ states as its destination and
one of the symbols $0,1,2,3$ as its output, this class may contain
up to $\left(4M\right)^{2M}$ codes. Searching this code space is
prohibitive due to its sheer size. However, we may employ techniques
to restrict the search to codes that are more likely to exhibit good
performance. Furthermore, we reduce the search space by identifying
subsets of codes that yield almost identical frame error rates and
retaining only one representative from each subset. For this, we apply
the following conditions:

(i) The two transitions emerging from each state must have different
output symbols. This ensures that any two distinct binary sequences
are mapped to two distinct codewords.

(ii) Among the total of $2M$ transitions in the state diagram, exactly
$\frac{2M}{4}$ must output $0$, $\frac{2M}{4}$ must output $1$,
$\frac{2M}{4}$ must output $2$, and $\frac{2M}{4}$ must output
$3$. This guarantees that the code is not biased toward any specific
symbol.

(iii) Each state must have exactly two incoming transitions.

(iv) From the subset of codes with the same topology, we retain only
one representative in our search space; where the concept of topology
is defined below.

\begin{figure}
\centering\includegraphics[scale=0.4]{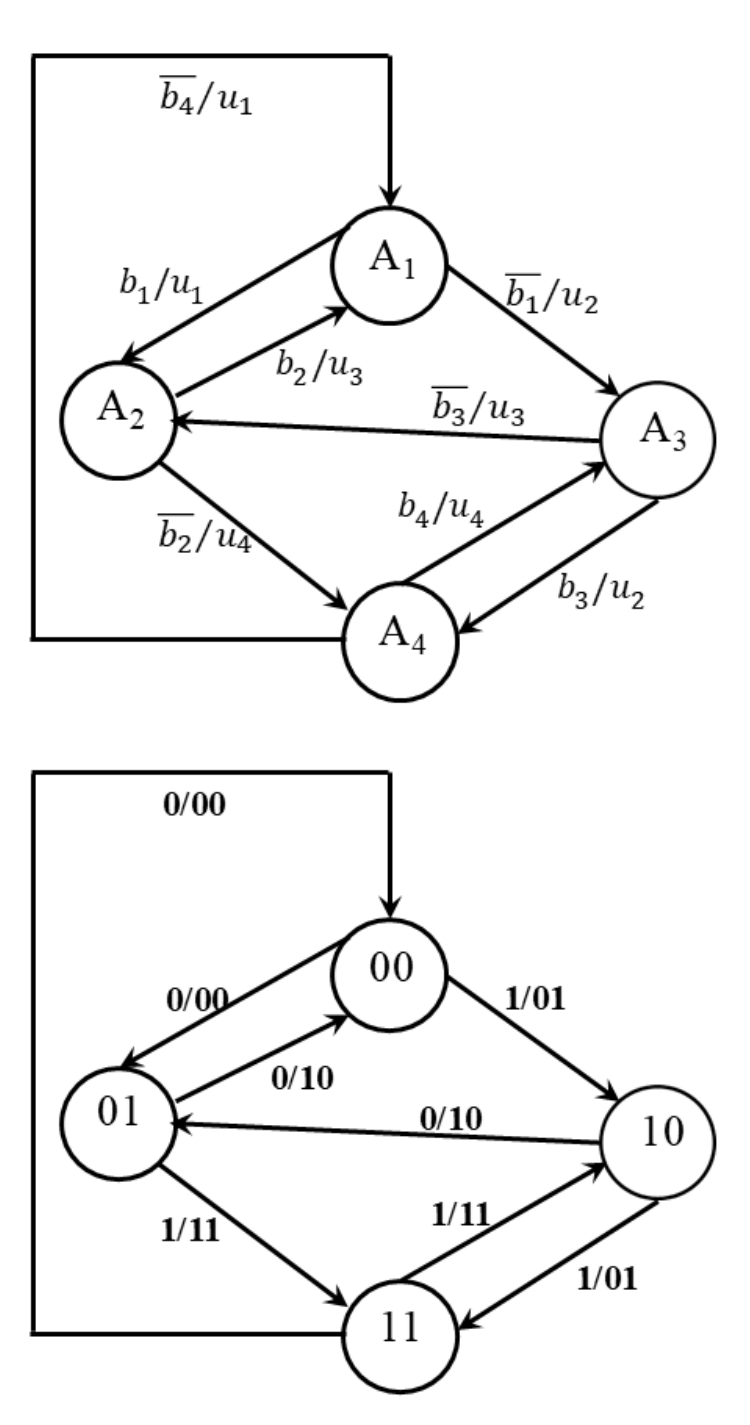}

\caption{An example topology of a subset of finite-state codes (top) and a
code with this topology (bottom). This code is identified as the optimal
$4$-state FS code.}\label{fig:An-example-topology}
\end{figure}

\begin{figure}
\centering\includegraphics[scale=0.3]{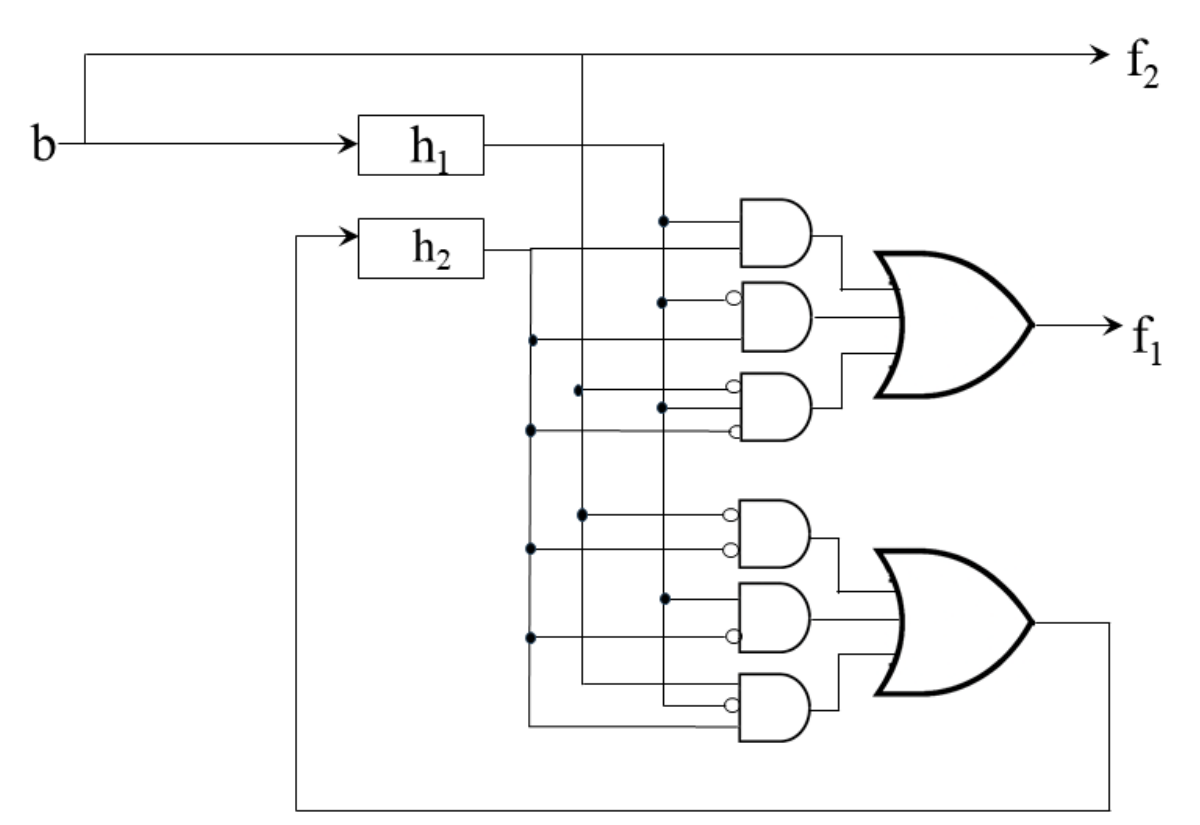}

\caption{Implementation of the encoder of the optimal $4$-state FS code.}\label{fig:Encoder-implementation}
\end{figure}

Figure \ref{fig:An-example-topology} illustrates what we mean by
\textit{topology}. The state diagram shown at the top of the figure
is an example of a code topology for a code with four states $A_{1},\ldots,A_{4}$,
where an input bit $b_{i}$, $i\in\left\{ 1:4\right\} $, results
in a transition between each pair of states, and an output 4-ary symbol
$u_{i}$, $i\in\left\{ 1:4\right\} $ is generated as a result of
this state transition. Also, $\overline{b}_{i}$, $i\in\left\{ 1:4\right\} $,
denotes complement of $b_{i}$. We note that if $\left(A_{1},A_{2},A_{3},A_{4}\right)$
is chosen as any permutation of states $\left(S_{0},S_{1},S_{2},S_{3}\right)$,
$\left(u_{1},u_{2},u_{3},u_{4}\right)$ as any permutation of $\left(0,1,2,3\right)$,
and $\left(b_{1},b_{2},b_{3},b_{4}\right)$ as any member of $\left\{ 0,1\right\} ^{4}$,
the resulting codes will differ only slightly. The variation arises
because the encoding process always starts from $S_{0}$ and the performance
may change slightly depending on which state is designated as $S_{0}$.
Nevertheless, all codes produced under this topology are expected
to yield almost identical performance, provided the code block length
$N$ is sufficiently large. The state diagram depicted at the bottom
of Figure \ref{fig:An-example-topology} illustrates one of the codes
with this topology. This code which is employed in Section \ref{sec:Numerical-Results}
as the \textit{optimal} four-state code, can be implemented as shown
in Fig. \ref{fig:Encoder-implementation}. Two shift registers holding
the memory bits $h_{1}h_{2}$ are employed, with states $S_{0}$ through
$S_{3}$ corresponding to the register values $00$, $01$, $10$,
and $11$, respectively. The $4$-ary outputs are represented as two
binary streams, $f_{1}f_{2}$. Using Karnaugh maps, we obtain the
following simplified update rules for the memory and output values:
\begin{equation}
\begin{array}{l}
f_{1}\leftarrow b.h_{2}+\overline{h_{1}}.h_{2}+h_{1}.\overline{b}.\overline{h_{2}}\\
f_{2}\leftarrow b\\
h_{1}\leftarrow b\\
h_{2}\leftarrow\overline{b}.\overline{h_{2}}+h_{1}.\overline{h_{2}}+b.h_{2}.\overline{h_{1}}
\end{array}\label{eq:encoder_rules}
\end{equation}
where $b$ denotes the input bit, and $"."$, $"+",$and $"\overline{\left(.\right)}"$
denote AND, OR, and complement, respectively.

It is worth noting that the two output bits of the encoder illustrated
in Fig. \ref{fig:Encoder-implementation} can be combined to form
a 4-ary symbol, which is then converted into one of the four DNA bases
by a DNA synthesizer. Hence, the length-$N$ sequence of these 4-ary
symbols can be converted into a DNA strand and stored in a DNA pool
\cite{Shomorony2021}. The performance of this finite-state code is
compared with that of a convolutional code in Fig. \ref{fig:code-design-example}
(both codes are concatenated with a marker code).

\begin{rem}
\label{rem:random-seq}As suggested in previous works including \cite{Gallager1961}
and \cite{Mercier2009}, adding a pseudo-random sequence that is known
to the decoder to every codeword may significantly improve the code
performance. Such a pseudo-random sequence can be incorporated into
our analysis by modifying $a_{1}$ and $a_{2}$ in Table \ref{tab:q-vals}
and Lemma \ref{lem:phi-2} as $a_{1}\oplus w_{n}$ and $a_{2}\oplus w_{n}$,
where $w_{n}$ denotes the $n$-th symbol of the pseudo-random sequence
and $\oplus$ denotes addition over the finite field $GF\left(4\right)$.
Codes designed by employing this technique are expected to demonstrate
improved performance. 
\end{rem}
\vspace{1mm}
 
\begin{rem}
\label{rem:genetic-alg}Note that for the four-state codes considered
in this section, applying the above conditions (i)-(iv) results in
a relatively small subset over which we may conduct an exhaustive
search to find an optimal code, defined as a code that minimizes the
right-hand side of (\ref{eq:Pe_ap_bet_alpha}). However, for codes
with a larger number of states, e.g., eight-state codes, the resulting
subset is too large to permit an exhaustive search. Therefore, when
the number of states is larger, evolutionary optimization algorithms,
such as the genetic algorithm, or deep learning approaches, such as
reinforcement learning, are natural methods for finding good codes
in this subset. 
\end{rem}

\section{Numerical Results}\label{sec:Numerical-Results}

In this section, we present numerical results to verify the accuracy
of our analysis and offer insights into the significance of code design.

\begin{figure}
\centering\includegraphics[scale=0.27]{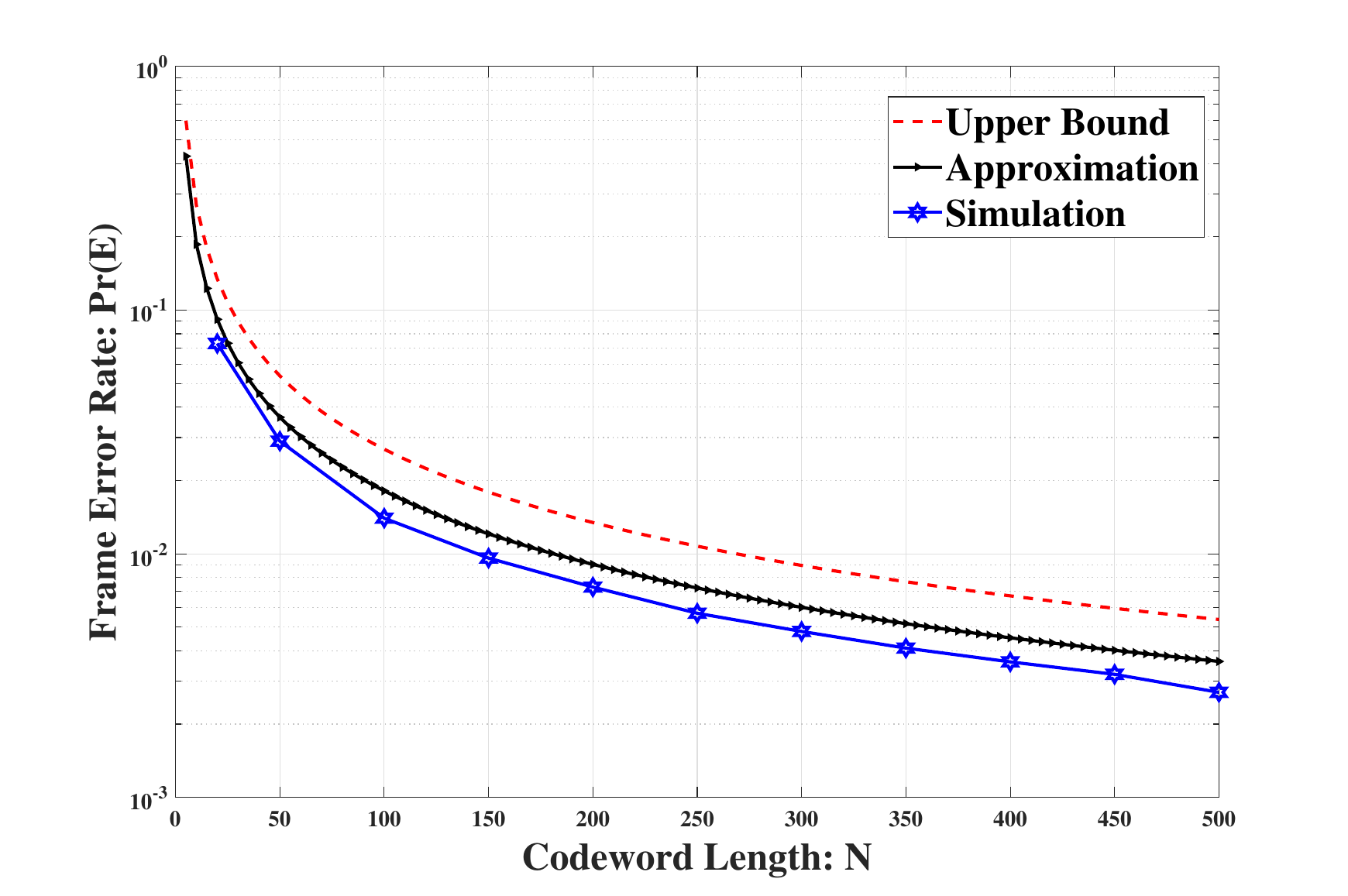}

\caption{Frame error rate, $\textup{Pr}\left(\mathcal{E}\right)$, for $\delta=1$
when a convolutional code with a generator matrix $G\left(X\right)=\left[1,1+X+X^{2}+X^{3}\right]$
and a marker pattern $\left(\textup{xxx12}\right)$ are employed.}\label{fig:delta-1-8state}
\end{figure}

\begin{figure}
\centering\includegraphics[scale=0.25]{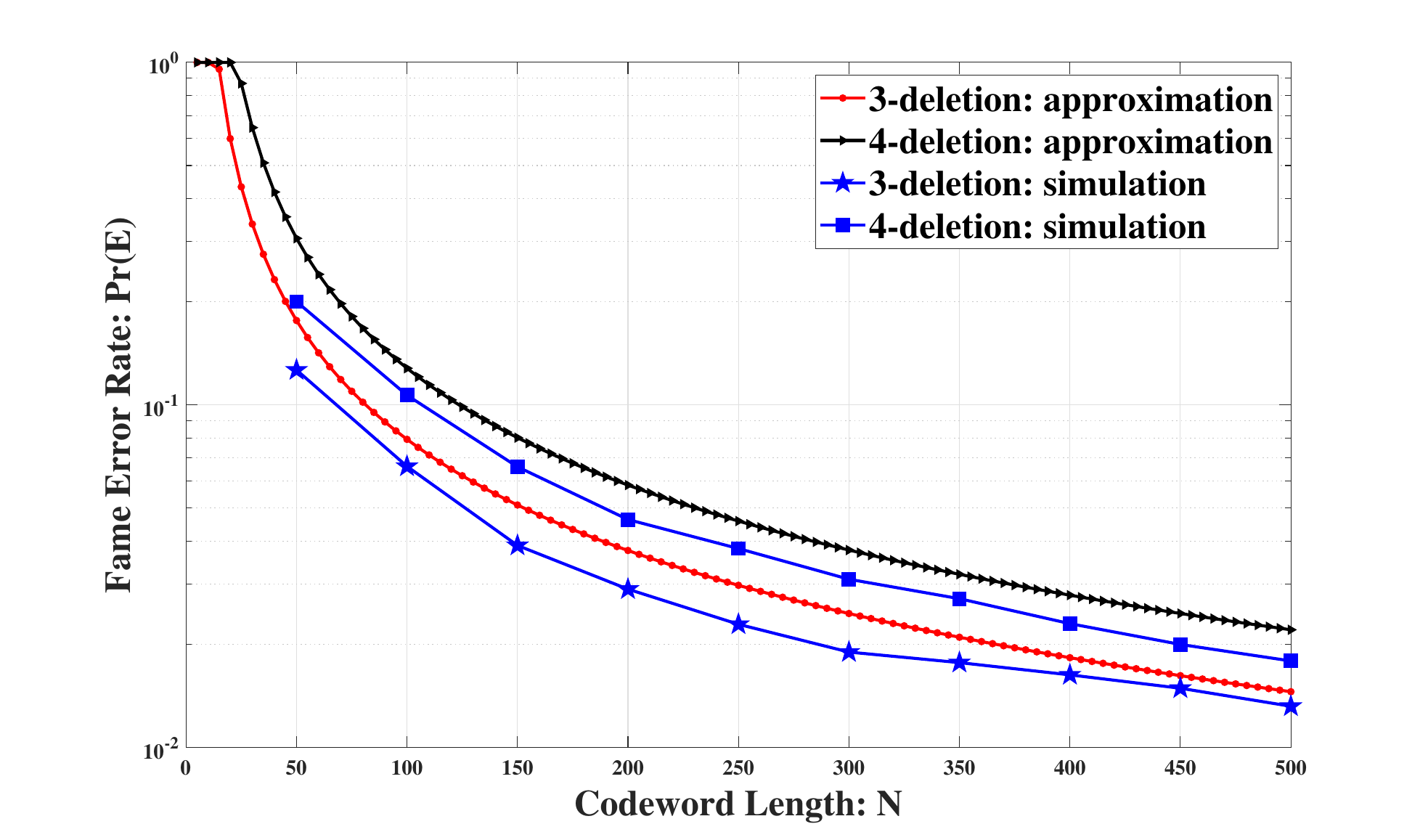}

\caption{Frame error rate, $\textup{Pr}\left(\mathcal{E}\right)$, for $\delta=3,4$
when a convolutional code with a generator matrix $G\left(X\right)=\left[1,1+X+X^{2}+X^{3}\right]$
and a marker pattern $\left(\textup{xxx12}\right)$ are employed.}\label{fig:delta-3-4-8state}
\end{figure}

Figure \ref{fig:delta-1-8state} shows the upper bound obtained in
(\ref{eq:Pe_ub_conv_mar}) and the approximation obtained in (\ref{eq:Pe_ap_bet_alpha})
versus the simulation results, when $\mathcal{C}$ is a convolutional
code with a generator matrix $G\left(X\right)=\left[1,1+X+X^{2}+X^{3}\right]$.
The marker pattern $\left(\textup{xxx12}\right)$ indicates that two
marker symbols with values 1 and 2 are periodically inserted after
every three symbols of the code $\mathcal{C}$. As shown in Fig. \ref{fig:delta-1-8state},
the approximation in (\ref{eq:Pe_ap_bet_alpha}) matches the simulation
results more closely. Also, Fig. \ref{fig:delta-3-4-8state} verifies
the accuracy of this approximation for higher values of $\delta$.

In our simulations, we randomly select a codeword and transmit it
through a channel that deletes $\delta$ symbols, chosen uniformly
at random. The set of admissible codewords corresponding to the received
vector is then generated according to (\ref{eq:Z_rho_set_general}),
and one of its members is selected uniformly at random as the decoding
result. An error is recorded if the decoding result differs from the
transmitted codeword. This procedure is repeated a sufficient number
of times, and the error probability is estimated as the ratio of the
number of errors to the total number of trials.

\begin{figure}
\centering\includegraphics[scale=0.25]{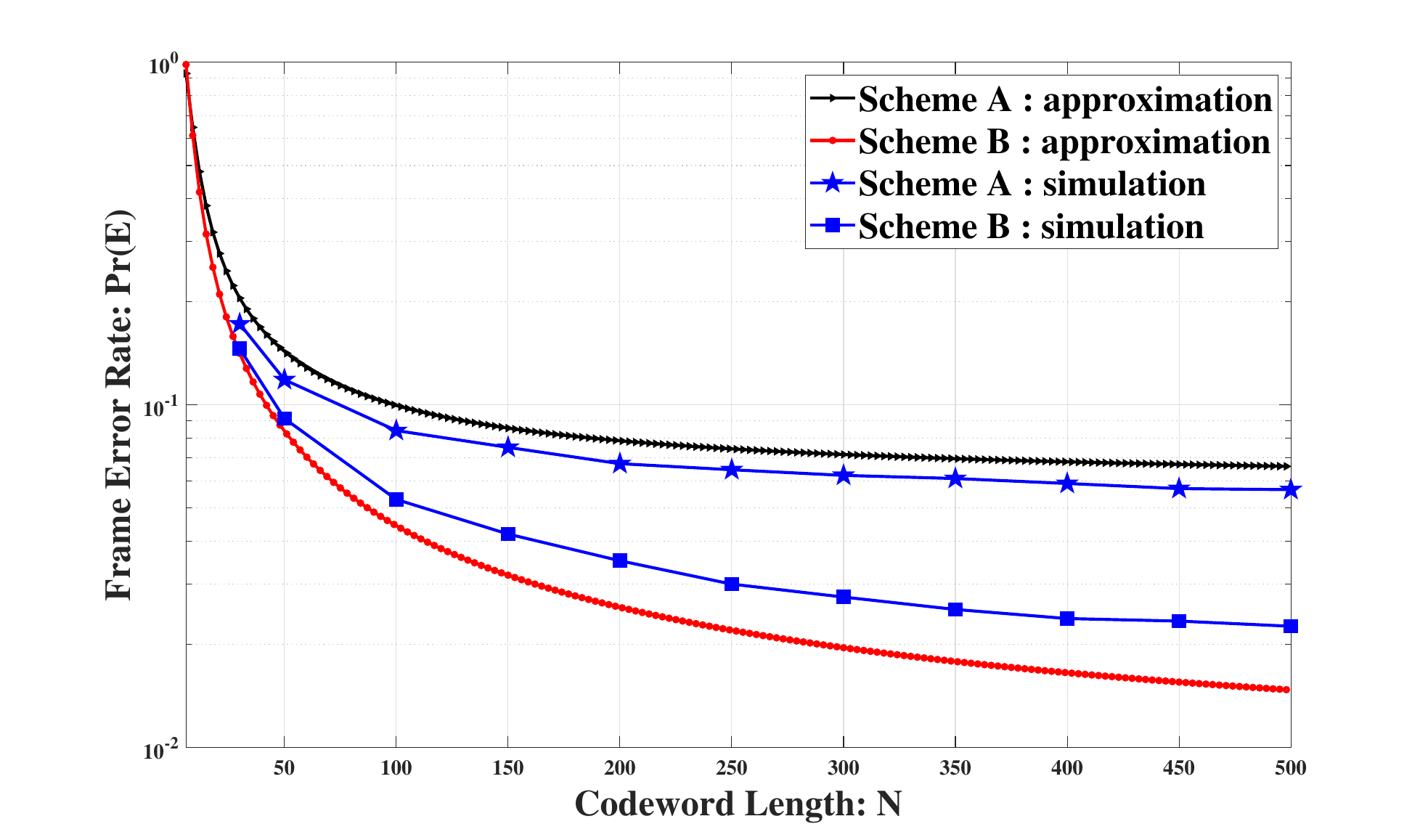}

\caption{Frame error rate, $Pr\left(\mathcal{E}\right)$, for $\delta=2$,
and two different coding schemes. In Scheme-A the finite-state code
is a convolutional code with a generator matrix $G\left(X\right)=\left[1,1+X+X^{2}\right]$
and a marker pattern $\left(\textup{xx3}\right)$ is employed; whereas
for Scheme-B the finite-state code is a convolutional code with a
generator matrix $G\left(X\right)=\left[1,\frac{1+X+X^{2}}{1+X^{2}}\right]$
and the marker pattern is $\left(\textup{xx1}\right)$.}\label{fig:delta-2-conv}
\end{figure}

Figure \ref{fig:delta-2-conv} illustrates the importance of code
design by comparing the performance of two different coding schemes.
It shows how variations in the convolutional code's generator polynomial
and the marker pattern affect the error probability. As observed,
Scheme-B significantly outperforms Scheme-A. While this improvement
is primarily due to the choice of convolutional code, the marker pattern
also contributes. Specifically, our simulations (not shown) confirm
that if the convolutional code in Scheme-A is preserved but the marker
pattern is changed to $\left(\textup{xx1}\right)$, the error rate
decreases by approximately 15\%.

\begin{figure}
\centering\includegraphics[scale=0.25]{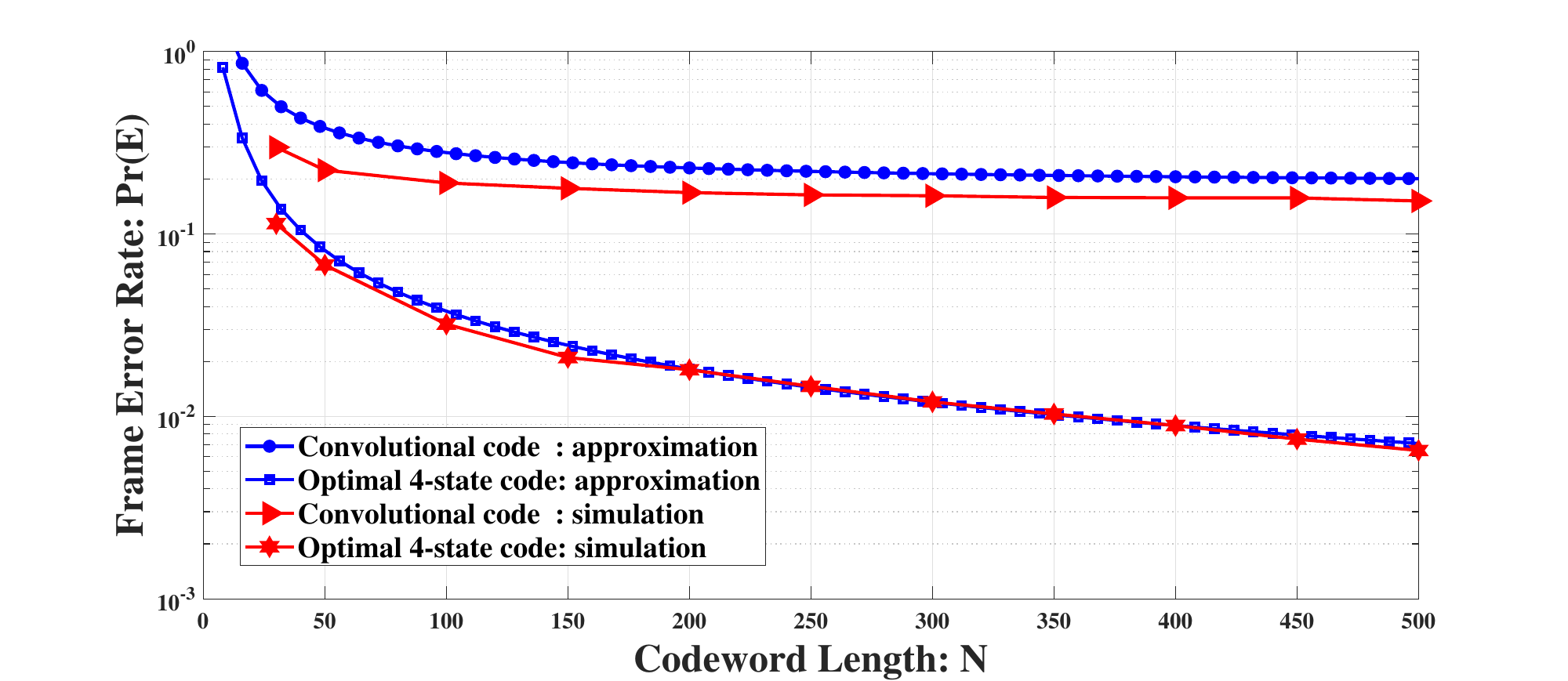}

\caption{Frame error rate, $\textup{Pr}\left(\mathcal{E}\right)$, for $\delta=2$
and marker pattern $\left(\textup{xxxxxx12}\right)$. The convolutional
code has the generator polynomial $G\left(X\right)=\left[1,\frac{1+X+X^{2}}{1+X^{2}}\right]$.
The optimal $4$-state FS code is implemented as explained in Section
\ref{sec:Code-Design}.}\label{fig:code-design-example}
\end{figure}

Figure \ref{fig:code-design-example} shows the frame
error rates achieved by a convolutional code and the four-state finite-state
(FS) code whose encoder is illustrated in Fig. \ref{fig:Encoder-implementation}.
Both codes are concatenated with a marker code that periodically inserts
two marker symbols, with values 1 and 2, after every six outer code
symbols. The selected four-state FS code is optimal in the sense that,
when concatenated with the marker code, it minimizes the right-hand
side of (\ref{eq:Pe_ap_bet_alpha}) among all four-state codes satisfying
conditions (i)-(iv) given in Section \ref{sec:Code-Design}. To find
this optimal code, we fixed the block length of the concatenated code
at $N=120$ and searched for the code that minimizes the right-hand
side of (\ref{eq:Pe_ap_bet_alpha}) at this block length. After identifying
this code, we verified that it continues to minimize the right-hand
side of (\ref{eq:Pe_ap_bet_alpha}) for all block lengths $120\leq N\leq1000$
(since every eight symbols of the concatenated code contain two marker
symbols, we only examined block lengths $N$ that are integer multiples
of $8$). We note that, to the best of our knowledge, there is no
general proof that a code minimizing the right-hand side of (\ref{eq:Pe_ap_bet_alpha})
at a given block length $N$ remains optimal for all larger block
lengths. Therefore, in general, the search must be conducted separately
for each target block length, and the optimal code may differ across
block lengths. As illustrated in Fig. \ref{fig:code-design-example},
the optimal FS code significantly outperforms the convolutional code.

\section{Conclusions}\label{sec:Conclusions}

We derived upper bounds and approximations on the frame error rate
of channel codes over deletion channels. The results were expressed
in terms of the cardinality of a set referred to as the set of joint
codeword-deletion patterns (JCD set). We computed the cardinality
of this set for a class of finite-state codes. To this end, we defined
a bipartite graph modeling the deletion process and a trellis diagram---the
JEC trellis---that models the simultaneous transmission of two independently
selected codewords over two independently realized deletion channels.
We showed that the cardinality of the JCD set is equal to the number
of paths on the JEC trellis that satisfy certain conditions, and we
proposed a recursive method to count these paths. The resulting approximation
yields FER values close to those obtained via simulation. Therefore,
the approach developed provides a practical tool for designing finite-state
codes that achieve lower error probabilities without relying on lengthy
simulations. Our numerical results confirm that the finite-state codes
designed using this analytical tool significantly outperform convolutional
codes over deletion channels.

While our focus was on 4-ary transmission, motivated by applications
such as DNA storage, the approach can be adapted to other input and
output alphabets. Future research directions include extending the
framework to schemes employing half-marker codes \cite{Haghighat2025}
and incorporating insertion and substitution errors into the analysis.

\section*{Appendix}

\subsection*{Proof of Lemma \ref{lem:phi-1}}

Assume that an STCD process is at a JEC state $\boldsymbol{H}_{k'}=\left(m'_{1},m'_{2},\theta'_{1},\theta'_{2},\boldsymbol{q}'\right)$
at stage $n-1$. At this stage, Enc-1 and Enc-2 are at states $S_{m'_{1}}$
and $S_{m'_{2}}$, respectively, and $\theta'_{1}$ and $\theta'_{2}$
deletions have occurred over Ch-1 and Ch-2, respectively. For convenience,
let us define $\sigma'_{0}=|\theta'_{1}-\theta'_{2}|$. The two channel
output sequences at this stage, denoted by $\boldsymbol{r}_{1,n-1}$
and $\boldsymbol{r}_{2,n-1}$, are such that one of these sequences
is $\sigma'_{0}$ symbols longer than the other. Also, the last $\sigma'_{0}$
symbols of the longer sequence are stored as the first $\sigma'_{0}$
elements of the vector $\boldsymbol{q}'$ (the remaining elements
of $\boldsymbol{q}'$ are zero).

During the $n$-th transmission step, Enc-$t$, $t=1,2$, may transition
to a state $S_{m_{t}}$ for which an immediate transition from $S_{m'_{t}}$
to $S_{m_{t}}$ is allowed by the finite-state encoder. Also, Ch-$t$,
$t=1,2$, may transition to a state $\theta_{t}=\theta'_{t}+1$ or
$\theta_{t}=\theta'_{t}$, depending on whether or not a deletion
is imposed by this channel during the $n$-th transmission step. Therefore,
the STCD process will transition to a JEC state $\boldsymbol{H}_{k}=\left(m_{1},m_{2},\theta_{1},\theta_{2},\boldsymbol{q}\right)$
for which $\left(m_{1},m_{2},\theta_{1},\theta_{2}\right)\in\mathcal{U}\left(m'_{1},m'_{2},\theta'_{1},\theta'_{2}\right)$,
and $\boldsymbol{q}$ stores the last $\sigma_{0}$ symbols of the
longer channel output sequence, $\boldsymbol{r}_{1,n}$ or $\boldsymbol{r}_{2,n}$,
where $\sigma_{0}=|\theta_{1}-\theta_{2}|$ is the difference between
the lengths of $\boldsymbol{r}_{1,n}$ and $\boldsymbol{r}_{2,n}$.
It remains to show that this vector $\boldsymbol{q}$ is determined
according to Table \ref{tab:q-vals}.

Recall that in Definition \ref{def:lem-phi1-notation} we defined
$\sigma_{t}$, $t=1,2$, such that $\sigma_{t}=1$ if the symbol transmitted
by Enc-$t$ at the $n$-th transmission step is deleted by Ch-$t$,
and $\sigma_{t}=0$ otherwise. Also, we defined $\sigma_{3}$ such
that $\sigma_{3}=1$ if $\boldsymbol{r}_{1,n-1}$ is longer than $\boldsymbol{r}_{2,n-1}$,
$\sigma_{3}=2$ if $\boldsymbol{r}_{2,n-1}$ is longer than $\boldsymbol{r}_{1,n-1}$,
and $\sigma_{3}=0$ if $\boldsymbol{r}_{1,n-1}$ and $\boldsymbol{r}_{2,n-1}$
have equal lengths. Equivalently, $\sigma_{3}=1$ if $\theta'_{1}<\theta'_{2}$,
$\sigma_{3}=2$ if $\theta'_{2}<\theta'_{1}$, and $\sigma_{3}=0$
if $\theta'_{1}=\theta'_{2}$. In the following, we consider all 12
possible combinations of $\left(\sigma_{1},\sigma_{2},\sigma_{3}\right)$
and, for each combination, show that the vector $\boldsymbol{q}$
is given by Table \ref{tab:q-vals}.

Let us begin by examining the combinations of $\left(\sigma_{1},\sigma_{2},\sigma_{3}\right)$
for which $\sigma_{1}=\sigma_{2}=1$. In these cases, both Ch-1 and
Ch-2 delete the symbols transmitted by Enc-1 and Enc-2 at the $n$-th
transmission step. Therefore, $\boldsymbol{r}_{1,n}=\boldsymbol{r}_{1,n-1}$
and $\boldsymbol{r}_{2,n}=\boldsymbol{r}_{2,n-1}$, which immediately
gives $\boldsymbol{q}=\boldsymbol{q}'$. Also, when $\left(\sigma_{1},\sigma_{2},\sigma_{3}\right)=\left(0,0,0\right)$,
the channel output sequences have equal lengths both before and after
the $n$-th transmission step. Therefore, in this case, $\boldsymbol{q}'$
and $\boldsymbol{q}$ are equal and are both all-zero vectors of length
$\delta$. In conclusion, when $\left(\sigma_{1},\sigma_{2},\sigma_{3}\right)$
takes one of the values $\left(1,1,0\right)$, $\left(1,1,1\right)$,
$\left(1,1,2\right)$, or $\left(0,0,0\right)$, we have $\boldsymbol{q}=\boldsymbol{q}'$.

When $\left(\sigma_{1},\sigma_{2},\sigma_{3}\right)=\left(0,0,1\right)$,
$\boldsymbol{r}_{1,n-1}$ is $\sigma'_{0}$ symbols longer than $\boldsymbol{r}_{2,n-1}$,
and its last $\sigma'_{0}$ symbols are equal to the first $\sigma'_{0}$
elements of $\boldsymbol{q}'$. Since $\sigma_{1}=\sigma_{2}=0$,
both $a_{1}$ and $a_{2}$ are received through Ch-1 and Ch-2, respectively.
Therefore, $\boldsymbol{r}_{1,n}=\left(\boldsymbol{r}_{1,n-1},a_{1}\right)$
and $\boldsymbol{r}_{2,n}=\left(\boldsymbol{r}_{2,n-1},a_{2}\right)$.
The vector $\boldsymbol{q}$ stores the last $\sigma_{0}$ symbols
of $\boldsymbol{r}_{1,n}$. In this case, the length difference between
$\boldsymbol{r}_{1,n}$ and $\boldsymbol{r}_{2,n}$ is equal to that
between $\boldsymbol{r}_{1,n-1}$ and $\boldsymbol{r}_{2,n-1}$; i.e.,
$\sigma_{0}=\sigma'_{0}$. However, the last $\sigma_{0}$ symbols
of $\boldsymbol{r}_{1,n}$ are the last $\sigma'_{0}-1$ symbols of
$\boldsymbol{r}_{1,n-1}$, followed by $a_{1}$. In other words, the
elements of $\boldsymbol{q}$ satisfy $q^{(i)}=q'{}^{(i+1)}$ for
$i=1,\ldots,\sigma_{0}-1$, $q^{(\sigma_{0})}=a_{1}$, and $q^{(i)}=0$
otherwise. It is straightforward to verify that such a vector $\boldsymbol{q}$
is equal to $f\left(\overleftarrow{\boldsymbol{q}'},\sigma_{0},a_{1}\right)$,
as given in Table \ref{tab:q-vals}. The shift operation resulting
in the vector $\overleftarrow{\boldsymbol{q}'}$ and the function
$f\left(\overleftarrow{\boldsymbol{q}'},\sigma_{0},a_{1}\right)$
which sets the $\sigma_{0}$-th element of $\overleftarrow{\boldsymbol{q}'}$
to $a_{1}$ are defined in Definition \ref{def:lem-phi1-notation}.
Using a similar argument, one may show that when $\left(\sigma_{1},\sigma_{2},\sigma_{3}\right)=\left(0,0,2\right)$,
$\boldsymbol{q}$ is equal to $f\left(\overleftarrow{\boldsymbol{q}'},\sigma_{0},a_{2}\right)$,
as given in Table \ref{tab:q-vals}.

When $\left(\sigma_{1},\sigma_{2},\sigma_{3}\right)=\left(0,1,0\right)$,
$\boldsymbol{r}_{1,n-1}$ and $\boldsymbol{r}_{2,n-1}$ have equal
lengths; therefore, $\boldsymbol{q}'$ is an all-zero vector. Also,
at the $n$-th transmission step, $a_{1}$ is received through Ch-1,
whereas $a_{2}$ is deleted by Ch-2. Therefore, $\boldsymbol{r}_{1,n}=\left(\boldsymbol{r}_{1,n-1},a_{1}\right)$
is one symbol longer than $\boldsymbol{r}_{2,n}=\boldsymbol{r}_{2,n-1}$;
i.e., $\sigma_{0}=1$. The last symbol of $\boldsymbol{r}_{1,n}$,
namely $a_{1}$, must be stored as the first element of $\boldsymbol{q}$.
Since $\boldsymbol{q}'$ is an all-zero vector and $\sigma_{0}=1$,
this can be accomplished by setting $\boldsymbol{q}=f\left(\boldsymbol{q}',\sigma_{0},a_{1}\right)$,
as given in Table \ref{tab:q-vals}. A similar argument shows that
when $\left(\sigma_{1},\sigma_{2},\sigma_{3}\right)=\left(1,0,0\right)$,
$\boldsymbol{q}=f\left(\boldsymbol{q}',\sigma_{0},a_{2}\right)$,
as given in Table \ref{tab:q-vals}.

When $\left(\sigma_{1},\sigma_{2},\sigma_{3}\right)=\left(0,1,1\right)$,
$\boldsymbol{r}_{1,n-1}$ is $\sigma'_{0}$ symbols longer than $\boldsymbol{r}_{2,n-1}$,
and its last $\sigma'_{0}$ symbols are stored as the first $\sigma'_{0}$
elements of $\boldsymbol{q}'$ (the remaining elements of $\boldsymbol{q}'$
are zero). Also, at the $n$-th transmission step, $a_{1}$ is received
through Ch-1, whereas $a_{2}$ is deleted by Ch-2. Therefore, $\boldsymbol{r}_{1,n}=\left(\boldsymbol{r}_{1,n-1},a_{1}\right)$
is $\sigma'_{0}+1$ symbols longer than $\boldsymbol{r}_{2,n}=\boldsymbol{r}_{2,n-1}$;
i.e., $\sigma_{0}=\sigma'_{0}+1$. Therefore, the elements of $\boldsymbol{q}$
are such that $q^{(i)}=q'{}^{(i)}$ for $i=1,\ldots,\sigma'_{0}$,
$q^{(\sigma'_{0}+1)}=a_{1}$, and $q^{(i)}=0$ otherwise. Since $\sigma_{0}=\sigma'_{0}+1$,
such a vector $\boldsymbol{q}$ is equal to $f\left(\boldsymbol{q}',\sigma_{0},a_{1}\right)$,
as given in Table \ref{tab:q-vals}. A similar argument shows that
when $\left(\sigma_{1},\sigma_{2},\sigma_{3}\right)=\left(1,0,2\right)$,
the vector $\boldsymbol{q}$ is equal to $f\left(\boldsymbol{q}',\sigma_{0},a_{2}\right)$,
as given in Table \ref{tab:q-vals}.

When $\left(\sigma_{1},\sigma_{2},\sigma_{3}\right)=\left(0,1,2\right)$,
$\boldsymbol{r}_{2,n-1}$ is $\sigma'_{0}$ symbols longer than $\boldsymbol{r}_{1,n-1}$,
and its last $\sigma'_{0}$ symbols are equal to the first $\sigma'_{0}$
elements of $\boldsymbol{q}'$. Also, at the $n$-th transmission
step, $a_{1}$ is received through Ch-1, whereas $a_{2}$ is deleted
by Ch-2. Therefore, $\boldsymbol{r}_{1,n}=\left(\boldsymbol{r}_{1,n-1},a_{1}\right)$
and $\boldsymbol{r}_{2,n}=\boldsymbol{r}_{2,n-1}$; i.e., $\boldsymbol{r}_{2,n}$
is $\sigma'_{0}-1$ symbols longer than $\boldsymbol{r}_{1,n}$, and
its last $\sigma'_{0}-1$ symbols must be stored in $\boldsymbol{q}$.
Therefore, $\boldsymbol{q}$ satisfies $q^{(i)}=q'{}^{(i+1)}$ for
$i=1,\ldots,\sigma'_{0}-1$, and $q^{(i)}=0$ otherwise; i.e., $\boldsymbol{q}=\overleftarrow{\boldsymbol{q}'}$,
as given in Table \ref{tab:q-vals}. Similarly, one may show that
when $\left(\sigma_{1},\sigma_{2},\sigma_{3}\right)=\left(1,0,1\right)$,
$\boldsymbol{q}=\overleftarrow{\boldsymbol{q}'}$, as given in Table
\ref{tab:q-vals}.

In summary, we have verified that, for each of the 12 possible combinations
of $\left(\sigma_{1},\sigma_{2},\sigma_{3}\right)$, the vector $\boldsymbol{q}$
is given by Table \ref{tab:q-vals}. This concludes the proof.

\subsection*{Proof of Lemma \ref{lem:phi-2}}

For clarity of notation, we drop the dependence of $a_{1}\left(k',k\right)$
and $a_{2}\left(k',k\right)$ on $k'$ and $k$ and refer to them
as $a_{1}$ and $a_{2}$, respectively, throughout this proof. We
also note that the parameters $\sigma_{1}$, $\sigma_{2}$, and $\sigma_{3}$
are defined in Definition~\ref{def:lem-phi1-notation}.

For $t=1,2$, let $\boldsymbol{r}_{t,n-1}$ and $\boldsymbol{r}_{t,n}$
denote the output sequences of Ch-$t$ at stages $n-1$ and $n$,
respectively. Also, let $l_{min}$ denote the minimum of the lengths
of $\boldsymbol{r}_{1,n-1}$ and $\boldsymbol{r}_{2,n-1}$. Using
Definition \ref{def:JEC} it is straightforward to observe that when
$\boldsymbol{r}_{1,n-1}$ and $\boldsymbol{r}_{2,n-1}$ do not have
equal lengths, the first element of vector $\boldsymbol{q}'$, denoted
by $q'{}^{\left(1\right)}$, is equal to the $\left(l_{min}+1\right)$-th
element of the longer vector. 

Let us first show that if $\Delta_{n}\left(k',k\right)=1$ then at
least one of the conditions given in the statement of Lemma \ref{lem:phi-2}
is satisfied. Using (\ref{eq:Delta_n_def}) and by recalling the definition
of the prefix-Hamming distance, it is straightforward to observe that
if $\Delta_{n}\left(k',k\right)=1$, then one of the following cases
has occurred:

-Ch-1 and Ch-2 had equal-length outputs at stage $n-1$ (i.e., $\sigma_{3}=0$)
and the lengths of both outputs increased at stage $n$ (i.e., $\sigma_{1}=\sigma_{2}=0$)
and the last symbols received through the two channels were not identical
(i.e., $a_{1}\neq a_{2}$). 

-One of the channels had a shorter output, with length $l_{min}$,
and the symbol transmitted over this channel was not deleted, increasing
the length of this channel's output to $l_{min}+1$, and the last
element of this output was not equal to the $\left(l_{min}+1\right)$-th
element of the output corresponding to the other channel. Since the
$\left(l_{min}+1\right)$-th element of the longer channel output
is equal to $q'{}^{(1)}$, as shown above, we conclude that in this
case either the second or the third condition given in the statement
of Lemma \ref{lem:phi-2} is true. For example, if Ch-2 had a shorter
output, then the conditions stated in this case are equivalent to
$\sigma_{3}=1$, $\sigma_{2}=0$, and $a_{2}\neq q'{}^{(1)}$.

Now, let us show that if at least one of the conditions given in Lemma
\ref{lem:phi-2} is satisfied then $\Delta_{n}\left(k',k\right)=1$. 

Let us begin by assuming that the first condition is satisfied, i.e.,
$\sigma_{3}=\sigma_{2}=\sigma_{1}=0$ and $a_{1}\neq a_{2}$. Since
$\sigma_{3}=0$, $\boldsymbol{r}_{1,n-1}$ and $\boldsymbol{r}_{2,n-1}$
have equal lengths. Furthermore, since $\sigma_{1}=\sigma_{2}=0$,
$a_{1}$ is received through Ch-1 and $a_{2}$ is received through
Ch-2. Therefore, $\boldsymbol{r}_{1,n}=\left(\boldsymbol{r}_{1,n-1},a_{1}\right)$
and $\boldsymbol{r}_{2,n}=\left(\boldsymbol{r}_{2,n-1},a_{2}\right)$
have equal lengths, and the value of $\Delta_{n}\left(k',k\right)$
is determined by comparing their last symbols, $a_{1}$ and $a_{2}$.
Since $a_{1}\neq a_{2}$ then $\Delta_{n}\left(k',k\right)=1$.

Now, let us assume that the second condition is satisfied, i.e., $\sigma_{3}=1$
and $\sigma_{2}=0$, and $a_{2}\neq q'{}^{\left(1\right)}$. Since
$\sigma_{3}=1$ then $\boldsymbol{r}_{1,n-1}$ is longer than $\boldsymbol{r}_{2,n-1}$.
Subsequently, as discussed above, $q'{}^{(1)}=r_{1,n-1}^{\left(l_{\min}+1\right)}$
where $l_{min}$ is the length of $\boldsymbol{r}_{2,n-1}$. Also,
since $\sigma_{2}=0$, $a_{2}$ is received through Ch-2, i.e., $\boldsymbol{r}_{2,n}=\left(\boldsymbol{r}_{2,n-1},a_{2}\right)$
and it has length $l_{min}+1$. Then, using (\ref{eq:Delta_n_def})
we observe that $\Delta_{n}\left(k',k\right)=1$ if $r_{1,n}^{\left(l_{\min}+1\right)}\neq r_{2,n}^{\left(l_{\min}+1\right)}$
and is zero otherwise. Since $r_{2,n}^{\left(l_{\min}+1\right)}=a_{2}$,
$r_{1,n}^{\left(l_{\min}+1\right)}=r_{1,n-1}^{\left(l_{\min}+1\right)}=q'{}^{(1)}$,
and $a_{2}\neq q'{}^{(1)}$, we conclude that $\Delta_{n}\left(k',k\right)=1$. 

Using similar arguments as given above, one may show that if the third
condition is satisfied, i.e., if $\sigma_{3}=2$ and $\sigma_{1}=0$,
and $a_{1}\neq q'{}^{\left(1\right)}$, then $\Delta_{n}\left(k',k\right)=1$.
This concludes the proof.

\subsection*{Proof of Lemma \ref{lem:average-embedding-num}}

Let us define: 
\begin{equation}
\mathcal{J}=\left\{ \left(j,\boldsymbol{l},\boldsymbol{l}'\right)\in\left\{ 1:|\mathcal{C}|\right\} \times\mathcal{L}_{N,\delta}^{2}\,\textup{s.t.}\,\text{\ensuremath{\boldsymbol{y}_{j,\boldsymbol{l}}=\boldsymbol{y}_{j,\boldsymbol{l}'}}}\right\} \label{eq:J_set_def}
\end{equation}
Consider an edge on the bipartite graph $\mathcal{G}_{\delta}\left(\mathcal{C}\right)$
between a codeword $\boldsymbol{v}_{j}$ and a right node $\boldsymbol{\rho}_{i}$,
with embedding number $g_{j,i}$. By definition, there exist $g_{j,i}$
vectors $\boldsymbol{l}\in\mathcal{L}_{N,\delta}$ such that $\boldsymbol{y}_{j,\boldsymbol{l}}=\boldsymbol{\rho}_{i}$.
Therefore, one may select vectors $\boldsymbol{l}$ and $\boldsymbol{l}'$
each in $g_{j,i}$ different ways such that $\boldsymbol{y}_{j,\boldsymbol{l}}=\boldsymbol{y}_{j,\boldsymbol{l}'}=\boldsymbol{\rho}_{i}$,
which implies there are $g_{j,i}^{2}$ tuples $\left(j,\boldsymbol{l},\boldsymbol{l}'\right)\in\mathcal{J}$
corresponding to this edge. Hence,

\begin{equation}
|\mathcal{J}|=\stackrel[j=1]{|\mathcal{C}|}{\sum}\stackrel[i=1]{|\mathcal{R}_{\delta}|}{\sum}g_{j,i}^{2}.\label{eq:J_cardinality}
\end{equation}
The sum of all embedding numbers $g_{j,i}$ equals the total number
of events $\mathcal{T}_{j,\boldsymbol{l}}$ which is ${N \choose \delta}|\mathcal{C}|$.
If $\mathcal{N}_{E}$ denotes the total number of edges in the graph,
the average embedding number is: 
\begin{equation}
\overline{g}=\frac{{N \choose \delta}|\mathcal{C}|}{\mathcal{N}_{E}}.\label{eq:gbar_NE}
\end{equation}
Since $\sum_{j,i}g_{j,i}={N \choose \delta}|\mathcal{C}|$ is constant,
we may apply the method of Lagrange multipliers to show that: 
\begin{equation}
\stackrel[j=1]{|\mathcal{C}|}{\sum}\stackrel[i=1]{|\mathcal{R}_{\delta}|}{\sum}g_{j,i}^{2}\geq\mathcal{N}_{E}\times\left(\overline{g}\right)^{2}\label{eq:gji_square_sum}
\end{equation}

Now, note that each tuple $\left(j,\boldsymbol{l},\boldsymbol{l}'\right)\in\mathcal{J}$
corresponds to an STCD process where the two codewords are identical
but the deletion patterns $\boldsymbol{l}$ and $\boldsymbol{l}'$
may differ. Furthermore, the condition $\boldsymbol{y}_{j,\boldsymbol{l}}=\boldsymbol{y}_{j,\boldsymbol{l}'}$
in (\ref{eq:J_set_def}) implies that this STCD process corresponds
to a path with a path metric of $1$ on the JEC trellis diagram. The
reason is that the condition $\boldsymbol{y}_{j,\boldsymbol{l}}=\boldsymbol{y}_{j,\boldsymbol{l}'}$
is satisfied if and only if $\Delta_{n}=0$ for all $n\in\left\{ 1:N\right\} $.
Also, since the two codewords are identical, their $n$-th symbols
match for all $n\in\left\{ 1:N\right\} $. Therefore, according to
(\ref{eq:phi_kk_def}) all branch gains for this path are $1$ and
subsequently the path metric is $1$.

Recall that $\alpha_{N,k}$ is defined as the number of length-$N$
paths with path metric $1$ and terminating at $\boldsymbol{H}_{k}$.
Therefore:

\begin{equation}
|\mathcal{J}|=\sum_{k\in\mathcal{K}_{\delta}}\alpha_{N,k}\label{eq:J_cardi_alpha}
\end{equation}

Now, from (\ref{eq:gbar_NE}) we have $\mathcal{N}_{E}\times\overline{g}={N \choose \delta}|\mathcal{C}|$
that gives $\mathcal{N}_{E}\times\left(\overline{g}\right)^{2}={N \choose \delta}|\mathcal{C}|\times\overline{g}$.
Also, from (\ref{eq:J_cardinality}) and (\ref{eq:J_cardi_alpha})
we observe that $\stackrel[j=1]{|\mathcal{C}|}{\sum}\stackrel[i=1]{|\mathcal{R}_{\delta}|}{\sum}g_{j,i}^{2}=\sum_{k\in\mathcal{K}_{\delta}}\alpha_{N,k}$.
Replacing $\mathcal{N}_{E}\times\left(\overline{g}\right)^{2}$ by
${N \choose \delta}|\mathcal{C}|\times\overline{g}$ and $\stackrel[j=1]{|\mathcal{C}|}{\sum}\stackrel[i=1]{|\mathcal{R}_{\delta}|}{\sum}g_{j,i}^{2}$
by $\sum_{k\in\mathcal{K}_{\delta}}\alpha_{N,k}$ in (\ref{eq:gji_square_sum})
gives $\overline{g}\leq\frac{\sum_{k\in\mathcal{K}_{\delta}}\alpha_{N,k}}{{N \choose \delta}|\mathcal{C}|}$
completing the proof.

% Author biographies (in manuscript author order).
\begin{IEEEbiography}[{\includegraphics[width=1in,height=1.25in,clip]{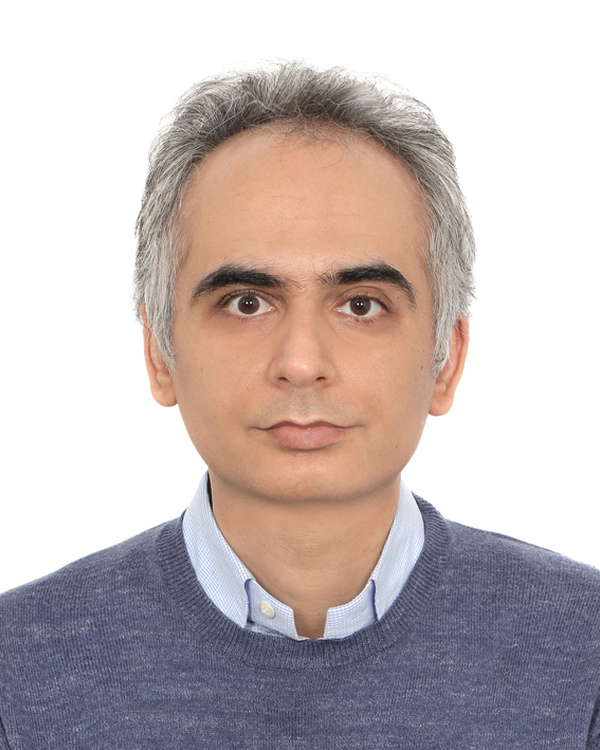}}]{Javad Haghighat}
received the B.Sc. and M.Sc. degrees in electrical engineering from the University of Tehran, Iran, in 2000 and 2002, respectively, and the Ph.D. degree in electrical engineering from Concordia University, Montreal, Canada, in 2007. He is currently an Associate Professor with the Department of Electrical and Electronics Engineering, TED University, Ankara, T\"urkiye. His research interests include source and channel coding, information theory, coding for channels with synchronization errors, DNA data storage, and applications of machine learning in communications and data storage systems.
\end{IEEEbiography}

\newpage % Start the second biography in the next column.
\begin{IEEEbiography}[{\includegraphics[width=1in,height=1.25in,clip]{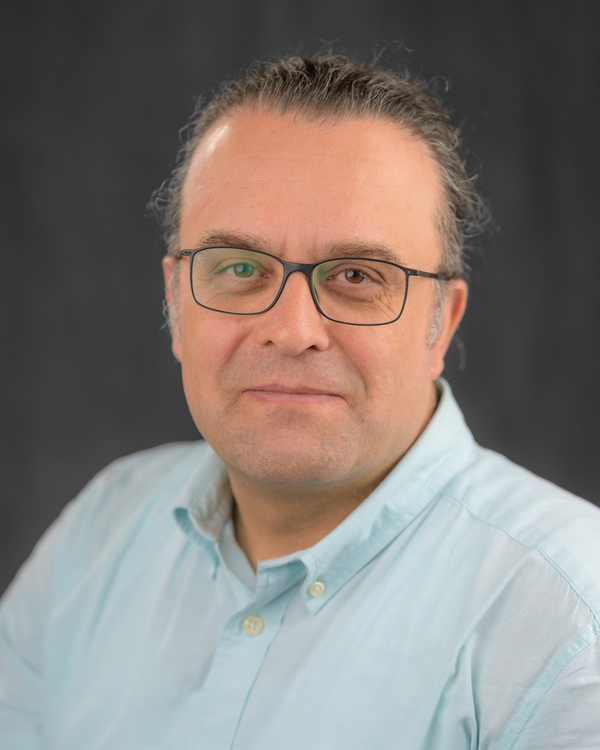}}]{Tolga M. Duman} (S'95--M'98--SM'03--F'11) is a Professor in the Electrical and Electronics Engineering Department at Bilkent University in Turkey. He received the B.S. degree from Bilkent University, Ankara, Turkey, in 1993, and the M.S. and Ph.D. degrees from Northeastern University, Boston, MA, USA, in 1995 and 1998, respectively, all in electrical engineering. Before joining Bilkent University in September 2012, he was a full professor with the School of ECEE at Arizona State University. Dr. Duman's current research interests are in systems, with a particular focus on communications and signal processing, including wireless and mobile communications, channel coding/modulation, coding for wireless communications, information theory, and data storage systems, as well as machine learning for communications and semantic communications/signal processing.

Dr. Duman is a Fellow of the IEEE, a recipient of the National Science Foundation CAREER Award, the IEEE Third Millennium Medal, and a European Research Council (ERC) Advanced Grant. He served on the editorial boards of various journals, including IEEE TRANSACTIONS ON WIRELESS COMMUNICATIONS and IEEE COMMUNICATIONS SURVEYS AND TUTORIALS. He also served as Editor-in-Chief of Elsevier's Physical Communication journal and IEEE TRANSACTIONS ON COMMUNICATIONS.
\end{IEEEbiography}
\end{document}